\documentclass[sigconf,nonacm]{acmart}

\usepackage{tikz}
\usetikzlibrary{positioning,arrows.meta,calc,fit,backgrounds}
\usepackage{pgfplots}
\usepackage{catchfile}
\pgfplotsset{compat=1.18}
\usepackage{booktabs}
\usepackage{tabularx}
\newcommand{\sysA}{Salli}
\newcommand{\flag}[1]{\texttt{-\/-#1}}
\newcommand{\cmd}[1]{\texttt{#1}}
\newcommand{\cfg}[1]{\textsf{#1}}
\newcommand{\finding}[1]{\textbf{#1}}

\definecolor{mcpc}{RGB}{37,99,165}
\definecolor{clic}{RGB}{212,106,20}

\renewcommand\footnotetextcopyrightpermission[1]{}
\newsavebox{\loopbox}
\newsavebox{\mcpbox}

\begin{document}

\title{CLI-First Development for AI Agents: An Experience Report Comparing CLI and MCP}

\author{Chandra Irugalbandara}
\affiliation{%
  \institution{Leaf Monkey Labs}
  \city{Colombo}
  \country{Sri Lanka}}
\email{chandra@leafmonkey.org}

\begin{abstract}
Teams that let AI agents use their software have to decide how to expose it. They can offer a command-line interface (CLI) that the agent drives from a shell, a Model Context Protocol (MCP) server with typed tools, or both, and they also have to decide what to tell the agent about the interface they pick. Practitioners argue that CLIs are cheaper for agents, but the few measurements disagree. This paper is an industrial experience report from one product, a personal-finance application that I develop alone with coding agents under a \emph{CLI-first} rule. Under this rule a capability is done only when it works from the CLI, and the CLI is the reference client for the other clients. With the rule only written down, CLI coverage fell behind until a dedicated phase restored it, and an agent working through the CLI found an approval gate that held only on the web path. I then held the product fixed and varied the protocol, what the agent was told about the interface, and whether it could compose operations into a script. The experiment covered six tasks, two models from one provider and one agent harness. In this setting, what the agent was told had a larger effect on cost than the protocol did. Agents that learned the CLI from its help cost 1.6 to 2 times as much as agents given the curated MCP server. With a one-page command sheet, the CLI cost about as much as the server on chains of dependent steps for the stronger model, and composed scripts cost 36--39\% less on two tasks that repeat an operation. On the other hand, composition also put many writes behind one tool call whose arguments were not visible before it ran. No person reviewed the runs, so the consequences for oversight are hypotheses. Follow-ups designed after these results, on the product as since rewritten, show the same pattern. All runs, transcripts and analyses are released.
\end{abstract}



\begin{lrbox}{\mcpbox}\begin{minipage}[t]{0.40\textwidth}\scriptsize\ttfamily
get\_trial\_balance()\\
get\_accounts()\\
create\_reminder("Review spending: General Expenses", "2026-04-30")\\
create\_reminder("Review spending: Fuel", "2026-04-30")\\
create\_reminder("Review spending: Pharmacy", "2026-04-30")\\
\textrm{\itshape\dots{} and 21 more \texttt{create\_reminder} calls}\par\vspace{3mm}\noindent
\begin{tikzpicture}[x=2.6mm, y=1mm]
\foreach \i in {0,1} \fill[black!40] (\i,0) rectangle +(0.72,3.4);
\foreach \i in {2,...,25} \fill[mcpc] (\i,0) rectangle +(0.72,3.4);
\end{tikzpicture}\par\vspace{1mm}
{\rmfamily\footnotesize 26 tool calls, one operation each: 2 reads, then 24 writes}
\end{minipage}\end{lrbox}
\begin{lrbox}{\loopbox}\begin{minipage}[t]{0.47\textwidth}\scriptsize
\begin{verbatim}
# call 1
salli accounts list --json > $TMPDIR/a.json 2>/dev/null
salli ledger trial-balance --json > $TMPDIR/tb.json
jq -r --slurpfile tb $TMPDIR/tb.json '.[]
  | select(.type=="expense") | [.id,.name,.currency,
    ($tb[0][.id]//"none")] | @tsv' $TMPDIR/a.json
# call 2
jq -r --slurpfile tb $TMPDIR/tb.json '.[]
  | select(.type=="expense" and .currency=="LKR")
  | select((($tb[0][.id]//"0")|tonumber)>20000)
  | .name' $TMPDIR/a.json |
while IFS= read -r n; do salli reminders add \
  "Review spending: $n" --due-date 2026-04-30 --json; done
\end{verbatim}\vspace{-1.2mm}\noindent
\begin{tikzpicture}[x=2.6mm, y=1mm]
\fill[black!40] (0,0) rectangle +(0.72,3.4);
\fill[clic] (1,0) rectangle +(0.72,3.4);
\end{tikzpicture}\par\vspace{1mm}
{\footnotesize 2 tool calls: one reads and filters, one loops over the 24 writes}
\end{minipage}\end{lrbox}

\begin{teaserfigure}
\centering
\begin{tikzpicture}[
  panel/.style={draw=#1, line width=0.9pt, rounded corners=3pt, inner sep=5pt, fill=#1!4},
  head/.style={font=\small\bfseries, text=#1, anchor=south west, inner xsep=0pt}]
\node[panel=mcpc] (m) {\usebox{\mcpbox}};
\node[head=mcpc] (mh) at (m.north west) {MCP server, 24 curated tools};
\node[panel=clic, right=8mm of m.north east, anchor=north west] (c) {\usebox{\loopbox}};
\node[head=clic] at (c.north west) {CLI with the command sheet, composed into a script};
\node[anchor=south west, font=\small, inner xsep=0pt] at ([yshift=1mm] mh.north west) {\textbf{Task:} ``Set a review reminder for every expense account over LKR 20{,}000.'' \quad Sonnet, large ledger, medians of three runs.};
\node[anchor=north west, font=\small, inner xsep=0pt] at ([yshift=-3mm] m.south west) {%
\setlength{\tabcolsep}{4pt}\begin{tabular}{@{}lrrrr@{}}
 & \textbf{Tool calls} & \textbf{Output tokens} & \textbf{Cost} & \textbf{Time} \\
\textcolor{mcpc}{\textbf{MCP}} & 26 & 4.1k & 11.7\textcent & 25\,s \\
\textcolor{clic}{\textbf{CLI}} & 2 & 0.9k & 4.4\textcent{} ($-$62\%) & 48\,s \\
\end{tabular}};
\end{tikzpicture}
\caption{\textbf{One CLI script replaced 26 MCP tool calls.} Composition saved the most in this cell. Over both repetition tasks the saving was 36--39\%, and on chains, CLI agents without the command sheet cost more than MCP (Section~\ref{sec:f1}). Left: an abridged trace. Right: the two calls of one run, with line breaks added.}
\label{fig:teaser}
\Description{A task banner reads: set a review reminder for every expense account over LKR 20,000; Sonnet, large ledger, medians of three runs. Two panels follow. Left, outlined in blue, MCP server with 24 curated tools: a list of tool calls, get_trial_balance, get_accounts, then create_reminder calls for General Expenses, Fuel and Pharmacy and 21 more, above a strip of 26 small bars, 2 grey reads and 24 blue writes. Right, outlined in orange, the CLI with the command sheet composed into a script: two shell commands; the first saves the account list and trial balance to files and lists expense accounts with jq, the second filters expense accounts over 20,000 with jq and loops over the names calling salli reminders add; below, a strip of 2 bars. A table underneath compares them: tool calls 26 against 2, output tokens 4.1k against 0.9k, cost 11.7 cents against 4.4 cents (62 percent less), time 25 seconds against 48 seconds.}
\end{teaserfigure}

\maketitle

\section{Introduction}

Agents are becoming a large share of the users of developer tools. Cloudflare reports that agents accounted for a quarter of the use of its command-line tool in March 2026, up from single digits a year earlier, and for 48\% by late September~\cite{cloudflare2026cf}. The same shift is visible inside product teams. In \sysA{}, the personal-finance product studied here, 75\% of commits carry a coding agent's co-authorship trailer. These agents need to run the software they change, not only compile it, and users are also starting to send agents of their own.

As a result, a team that exposes a product to agents faces an engineering decision that did not exist a few years ago. It can give agents a command-line interface (CLI), a Model Context Protocol (MCP) server~\cite{mcp2024spec}, or both, and it must decide what to tell them about it. Most of the argument so far is from first principles. One side says that a CLI is cheaper because MCP loads every tool definition into the model's context~\cite{schmitt2026circleci,qi2026ibm}. The other side says that a CLI costs more because every call starts a process and the agent has to learn the commands~\cite{mindstudio2026mcpcli}. The few measurements disagree by more than an order of magnitude across set-ups~\cite{alier2026scaffolding,zechner2025mcpcli,mao2026smithery,hou2026scale}. What a team cannot easily find is a measurement on its own kind of product that separates the protocol from two things that usually come with it, namely the description the agent receives and whether the agent can compose operations into a program.

This paper reports how one developer, its author, settled the question for one product, and what the measurements showed and did not show. It has two parts. The first part is an experience report on \emph{CLI-first development}. This process has two rules. A capability is done only when it works from the product's CLI, and the CLI is the \emph{reference client} against which the product's other clients, including the web application and the MCP server, are checked. The second part is an exploratory experiment on the same product. I held the product fixed and varied the interface its agents used (Figure~\ref{fig:teaser}). The experiment crossed three factors: the \emph{protocol} (MCP tool calls or shell commands), what the agent \emph{knows} about the interface before it starts, and whether it may \emph{compose} operations into one program. If the interface did not matter, every configuration would cost the same as \sysA{}'s curated MCP server, and every ratio reported here would be 1.

\paragraph{Scope}
The evidence comes from one product in early access, built by one developer, whose users do not yet reach it through MCP. It also comes from six tasks that I wrote, and from two models of one provider in one agent harness. The experiment can show what happened in this setting and which factors changed cost there. It cannot show how often a CLI beats an MCP server, and its findings should be treated as hypotheses for other products. I formed the research questions after the first collection wave and designed the follow-ups after the main results, so the whole study is exploratory.

\paragraph{Findings}
The main experiment (704 runs over 12 task--ledger cells and two models) gave five findings, and the follow-ups gave two more. For each one I give the plain statement first and then the number.
\begin{itemize}
\item \finding{F1. Learning a CLI from its help was expensive.} An agent that had to read the CLI's help cost 1.6 to 2 times as much as an agent given the curated MCP server's schemas (RQ1; Section~\ref{sec:f1}).
\item \finding{F2. A generated MCP server cost more than a curated one.} A server generated from the CLI had four times the tools and returned fuller results, and it cost 1.3 to 1.8 times as much (RQ2; Section~\ref{sec:f2}).
\item \finding{F3. With a one-page command sheet, the CLI roughly matched the server on chains.} For the stronger model, Sonnet, the composed CLI could not be told apart from the curated server. For the weaker model, Haiku, it cost 1.2 times as much (RQ3; Section~\ref{sec:f3}).
\item \finding{F4. Composition paid when an operation repeated.} On two tasks that repeat an operation, the same configuration cost 36--39\% less than the curated server (RQ3; Section~\ref{sec:f4}).
\item \finding{F5. Composition changed what a reviewer would be shown.} Composed agents put up to 25 writes behind one tool call, and the arguments were usually computed inside the script. Agents on both protocols also sometimes reported a success they had not achieved. These are properties of the traces, since no person reviewed the runs (RQ4; Section~\ref{sec:f5}).
\item \finding{F6. Which parts of the sheet mattered depended on the model.} Removing its options raised the weaker model's cost on chains, but not the stronger model's (Section~\ref{sec:f6}).
\item \finding{F7. On the rewritten product, the composed CLI cost less than its server, partly because the server grew.} It cost 0.60--0.90 times as much as the server on chains and 0.32--0.48 times as much on repetition tasks (Sections~\ref{sec:f7} and~\ref{sec:isolation}).
\end{itemize}
Overall, in this product the description an agent received mattered more for cost than the protocol that carried it. On chains, replacing a CLI agent's help with a command sheet (1.1k tokens of usage, options and output shapes, generated from the CLI) reduced its cost relative to the server by more than the gap that was left between them.

\noindent The paper makes four contributions:
\begin{enumerate}
\item a definition of CLI-first development and an experience report of it in one product (Sections~\ref{sec:principle} and~\ref{sec:cases});
\item a caching-aware cost model of what an interface costs an agent, tested against the measured runs (Section~\ref{sec:mcp});
\item an exploratory experiment and three follow-up waves on that product, with every run, transcript and analysis released (Sections~\ref{sec:experiment} and~\ref{sec:followup});
\item a comparison of how the two interfaces represent, execute and expose operations, with guidance on when each helps (Section~\ref{sec:interaction}), and principles and controls labelled by the evidence behind each (Sections~\ref{sec:principles} and~\ref{sec:guardrails}).
\end{enumerate}

\section{Related Work}
\label{sec:related}

\paragraph{Delegation and oversight}
The debate between direct manipulation and delegation to agents is older than large language models~\cite{shneiderman1997direct,maes1994agents}. Norman warned that delegation works only when people keep an accurate sense of what the agent is doing and can take control back~\cite{norman1994agents}. Horvitz's mixed-initiative principles~\cite{horvitz1999principles} and the guidelines for human-AI interaction by Amershi et al.~\cite{amershi2019guidelines} turn that concern into design advice. Research on automation describes how oversight degrades. The operator of a highly automated system is left with the hardest decisions and the least practice at them~\cite{bainbridge1983ironies}, the right level of automation is different for each stage of a task~\cite{parasuraman2000model}, and trust has to be calibrated to reliability~\cite{lee2004trust}. An agent narrows the person's gulf of execution but can widen their gulf of evaluation~\cite{hutchins1985direct}, and stating intent is itself hard for non-experts~\cite{nielsen2023paradigm,zamfirescu2023johnny}. F5 is relevant to both gulfs.

\paragraph{Agent-computer interfaces and tool use}
SWE-agent showed that interface design changes agent performance. A purpose-built interface resolved 18.0\% of SWE-bench Lite tasks~\cite{jimenez2024swebench}, against 11.0\% for a plain shell~\cite{yang2024sweagent}. CodeAct found that acting through executable code outperformed JSON and text tool calls by up to 20\% in success rate across 17 models~\cite{wang2024codeact}. InterCode and Terminal-Bench evaluate agents in shells~\cite{yang2023intercode,merrill2026terminalbench}. Documentation alone lets models use unfamiliar tools about as well as demonstrations do~\cite{hsieh2023tooldoc}, and ReWOO and LLMCompiler reduce model invocations by planning tool calls ahead~\cite{xu2023rewoo,kim2023llmcompiler}. Translating language into shell commands is also a long-studied problem~\cite{lin2018nl2bash}.

\paragraph{GUI, API, CLI and MCP agents}
GUI agents beat CLI agents on 440 desktop tasks until the missing capabilities of the CLI were filled in~\cite{zhou2026guicli}, and they take 2.7 to 4.3 times more steps than necessary~\cite{abhyankar2025osworldhuman}. API-first and hybrid agents are faster~\cite{lu2024axis,zhang2025apigui,zhang2025ufo2}, and MCP tools raise the success of computer-use agents~\cite{jia2025osworldmcp}. Comparisons of MCP and CLIs do not agree. Across seven scaffoldings, paired MCP-to-CLI cost ratios ranged from 0.43 to 29~\cite{alier2026scaffolding}. In 120 runs, MCP was 23\% faster and 2.5\% cheaper than an equivalent CLI~\cite{zechner2025mcpcli}. Two studies held a backend fixed. Smithery made 756 runs against public APIs and found native MCP ahead of a CLI with descriptions on GitHub's REST API in success, tokens and time~\cite{mao2026smithery,nordicapis2026mcpcli}. Scale Labs used 50 long-horizon tasks and found that the advantage of the CLI depended on model and task, and mattered little for frontier models~\cite{hou2026scale}.

\paragraph{Practice and lineage}
``Agent experience'' has become a design concern~\cite{biilmann2025ax,baer2026agentsfirst}, and more products now give the UI and the agent one set of actions~\cite{builderio2026app,posthog2026golden}. For CLI input, named flags beat single JSON payloads on accuracy and cost~\cite{mastykarz2026dont,poehnelt2026rewrite}, and Mistral gives every interactive prompt a flag~\cite{mistral2026spaces}. The architecture underneath CLI-first is old. It draws on composable programs~\cite{mcilroy1978unix}, ports and adapters~\cite{cockburn2005hexagonal}, command-line design guidance~\cite{clig2020} and API usability research~\cite{myers2016api}, and the decay of a shared interface is a form of architecture erosion~\cite{perry1992foundations,desilva2012erosion}. CLI-first differs from API-first because it names the client that must work first and gives that client the role of reference.

\paragraph{How this study differs}
The fixed-backend studies of Smithery and Scale Labs are the closest to this one. This study differs from them in three ways. (1) It varies what the agent knows about the interface and whether it may compose as separate factors, so that their effects can be told apart. (2) It breaks cost down by token type under prompt caching and models it, instead of reporting only totals. (3) It scores the database state of a production product instead of the agent's answer.

\section{CLI-First Development}
\label{sec:principle}

A team practises CLI-first development when it follows two rules:
\begin{description}
\item[R1, completeness.] A capability is done only when it works from the product's CLI. Other clients may ship it at the same time or later, but not instead.
\item[R2, reference.] The CLI is the reference client. If the web application, the MCP server or an embedded assistant disagrees with the CLI about what the product does, that disagreement is a defect in one of them, and the checks written against the CLI define the expected behaviour.
\end{description}
R1 without R2 gives coverage that can drift. R2 without R1 gives a reference for only part of the product.

\begin{figure}[t]
\centering
\begin{tikzpicture}[
  box/.style={draw, rounded corners=2pt, align=center, font=\footnotesize, minimum height=9mm, inner sep=2pt},
  surf/.style={box, minimum width=1.4cm, text width=1.3cm},
  cli/.style={box, draw=clic, fill=clic!12, very thick, minimum width=1.55cm, text width=1.4cm},
  mcps/.style={surf, draw=mcpc, fill=mcpc!8},
  core/.style={box, fill=black!6, minimum width=8.1cm, minimum height=7mm, font=\small},
  agent/.style={box, dashed, minimum height=8mm, inner xsep=3pt},
  >={Stealth[length=1.8mm]}
]
\node[cli] (cli) {\textbf{CLI}\\reference};
\node[surf, right=1.5mm of cli] (api) {HTTP API};
\node[mcps, right=1.5mm of api] (mcp) {MCP server\\(OAuth)};
\node[surf, right=1.5mm of mcp] (gui) {Web and\\mobile apps};
\node[surf, right=1.5mm of gui] (emb) {Embedded\\agent};
\node[core, below=6mm of $(cli.south west)!0.5!(emb.south east)$] (core) {Core: domain logic, rules, data, controls};
\foreach \s in {cli,api,mcp,gui,emb} { \draw[->] (\s.south) -- (\s.south |- core.north); }
\node[agent, text width=1.9cm, above=6mm of cli] (coding) {Coding and operators' agents};
\node[agent, text width=1.9cm] (users) at (mcp |- coding) {Users' agents (no shell)};
\coordinate (pc) at ($(gui)!0.5!(emb)$);
\node[agent, text width=2.6cm, minimum height=8mm] (people) at (pc |- coding) {People};
\draw[->] (coding) -- (cli);
\draw[->] (users) -- (mcp);
\draw[->] (people.south -| gui) -- (gui);
\draw[->] (people.south -| emb) -- (emb);
\end{tikzpicture}
\caption{\textbf{Every client calls one core; the CLI is the reference.} Dashed boxes: who uses each client.}
\label{fig:arch}
\Description{A diagram with a core at the bottom and five clients above it, each pointing down to the core: the CLI, highlighted in orange as the reference; the HTTP API; an MCP server with per-user OAuth access, in blue; the web and mobile apps; and an embedded agent. Above, in one row, coding and operators' agents point to the CLI, users' agents without a shell point to the MCP server, and people point to the apps and the embedded agent.}
\end{figure}
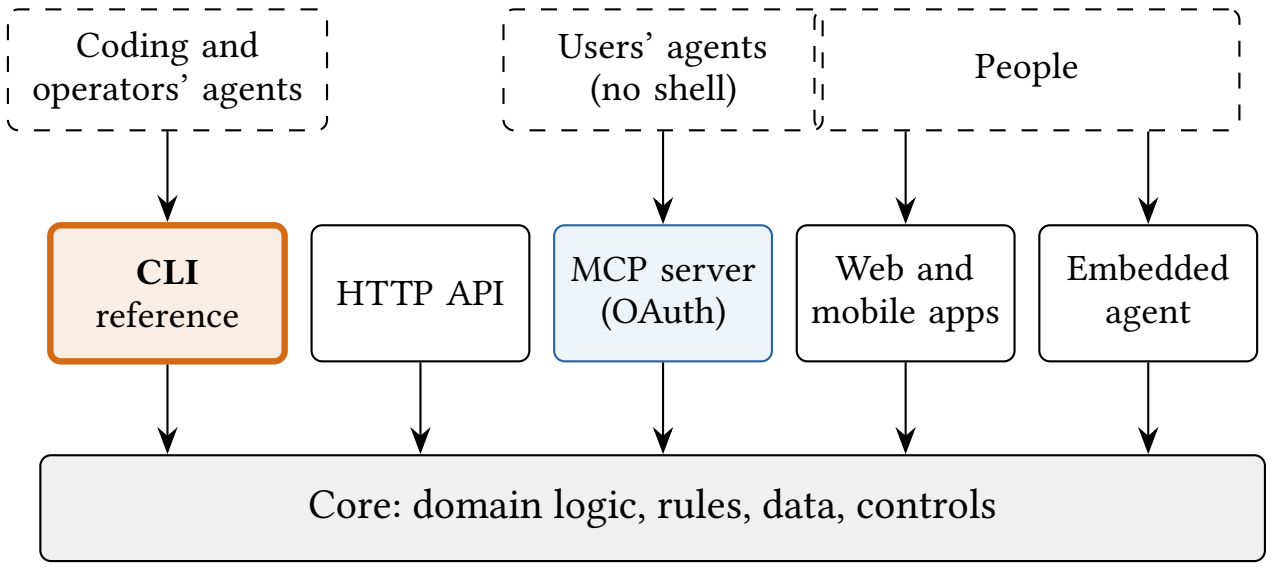

Three kinds of agent use such a product (Figure~\ref{fig:arch}). Coding agents and operators' agents run in a shell and are the main users of the CLI. Embedded agents call the same core operations and get no more power than any other client. Users' agents usually run where there is no shell, and they reach \sysA{} through an MCP server that OAuth binds to one user's data. CLI-first serves this last group only indirectly. It makes every capability a scriptable operation that any protocol can expose, but it does not guarantee that a protocol will expose it. For example, \sysA{}'s open-source core has 125 CLI commands but only 24 MCP tools.

The analogy with mobile-first~\cite{wroblewski2009mobile,wroblewski2011mobile} holds for the order of work but fails on constraint. Mobile-first started from the most limited client, whereas CLI-first starts from the most capable one, and its new user is an agent acting for a person. Accessibility is a closer precedent. The interfaces that expose an application to a screen reader stay complete only where teams treat gaps as defects.

\section{A CLI-First Product}
\label{sec:cases}

\paragraph{Method}
I studied \sysA{}, a personal finance and tax product for Sri Lanka. Its agent guidance adopts the CLI-first rule, and I develop it alone, with coding agents. The design is a single-case study with me as participant-observer, in the tradition of autobiographical design~\cite{neustaedter2012autobiographical}, and it follows case-study guidance from software engineering~\cite{runeson2009case}. The data are the product's git history (417 commits), its architecture documents and its commit messages at a fixed snapshot (13 September 2026). For CLI coverage I counted CLI commands and API route handlers, excluding authentication, at a series of dates. The ratio of the two counts is only a proxy for parity, since it does not map commands to routes. For agent involvement I counted commits whose message contains a \texttt{Co-Authored-By: Claude} trailer. The case can show what happened in one product, but it cannot show how often CLI-first works elsewhere. The commit messages were themselves written with agent assistance, so they may be more explicit, and more favourable, than an independent record~\cite{bird2009git}.

\subsection{Coverage fell behind under a written rule and recovered in a dedicated phase}
\sysA{} combines a double-entry ledger, a versioned tax engine and AI agents that explain a user's financial position. Its domain core has no input/output or framework imports, and its CLI and HTTP API build their services through one composition function. The project's agent guidance states the order of work as ``Core + CLI first --- all domain logic runs from the terminal before any HTTP server exists,'' then the API, then the web and mobile clients. 311 of its 417 commits carry an agent trailer.

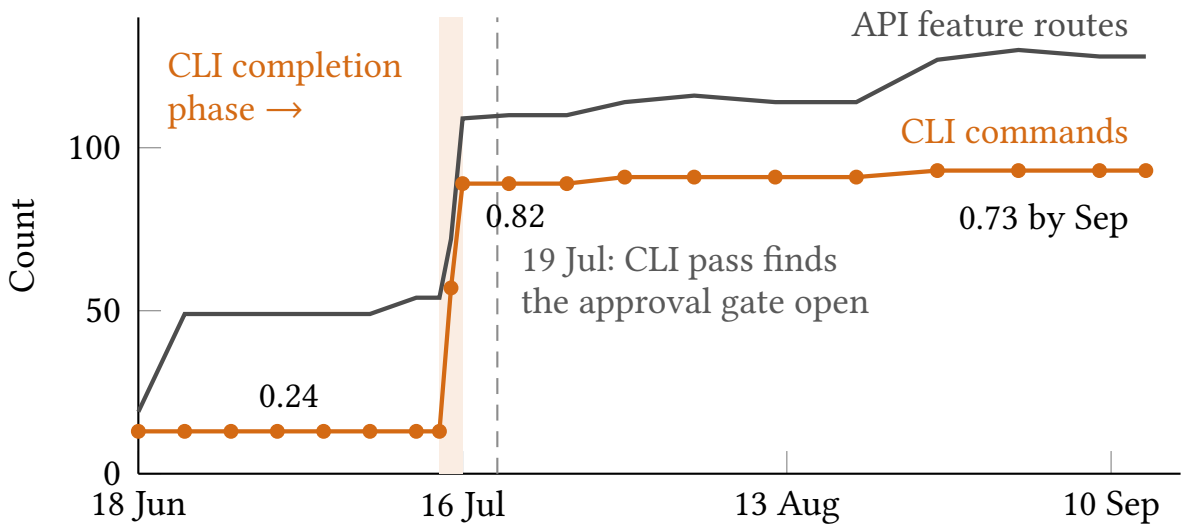
\begin{figure}[t]
\centering
\begin{tikzpicture}
\begin{axis}[width=\columnwidth, height=4.6cm, xmin=0, xmax=90, ymin=0, ymax=140, clip=false,
  xtick={0,28,56,84}, xticklabels={18 Jun, 16 Jul, 13 Aug, 10 Sep}, ytick={0,50,100}, ylabel={Count},
  tick label style={font=\footnotesize}, label style={font=\footnotesize}, axis lines*=left]
\fill[clic!12] (axis cs:26,0) rectangle (axis cs:28,140);
\draw[black!45, densely dashed] (axis cs:31,0) -- (axis cs:31,140);
\node[font=\footnotesize, text=clic, anchor=south west, align=left, inner sep=1pt] at (axis cs:2,104) {CLI completion\\phase \rlap{$\rightarrow$}};
\node[font=\footnotesize, text=black!65, anchor=north west, align=left, inner sep=1pt] at (axis cs:32.5,72) {19 Jul: CLI pass finds\\the approval gate open};
\addplot[thick, mark=none, color=black!70] table[x=day, y=api_feature_routes, col sep=comma] {data/salli_coverage.csv};
\addplot[thick, mark=*, mark size=1pt, color=clic] table[x=day, y=cli_commands, col sep=comma] {data/salli_coverage.csv};
\node[font=\footnotesize, text=black!70, anchor=south east] at (axis cs:87,129) {API feature routes};
\node[font=\footnotesize, text=clic, anchor=south east] at (axis cs:87,96) {CLI commands};
\node[font=\footnotesize, anchor=south] at (axis cs:13,15) {0.24};
\node[font=\footnotesize, anchor=north west] at (axis cs:28.5,88) {0.82};
\node[font=\footnotesize, anchor=north east] at (axis cs:87,88) {0.73 by Sep};
\end{axis}
\end{tikzpicture}
\caption{\textbf{CLI coverage fell under a written rule until a dedicated phase restored it.} Numbers: CLI commands per API feature route. Authentication routes excluded.}
\label{fig:parity}
\Description{A line chart over \sysA{}'s first 87 days, from 18 June to 13 September 2026. API feature routes, in grey, rise from 19 to 128; CLI commands, in orange, stay at 13 until day 27, jump to 89 by day 28 and reach 93. A shaded band marks the CLI completion phase on days 26 to 28, and a dashed line on 19 July marks the CLI pass that found the approval gate open. Labels give commands per route: 0.24 before the phase, 0.82 after it, and 0.73 by September.}
\end{figure}

\finding{The rule did not hold on its own.} An HTTP API with 19 feature routes existed from the first day. Over the next four weeks the API grew while the CLI did not, and by 14 July the CLI had 13 commands against 54 feature routes, a ratio of 0.24 (Figure~\ref{fig:parity}). The roadmap then put a ``CLI completion'' phase ahead of new domain work, and within two days the ratio reached 0.82. Five domains built immediately afterwards each received core logic, API routes and a CLI command group within about twelve minutes, in one agent session. Coverage then fell to 0.73 as the API gained routes that the CLI did not have. The open-source core now runs a continuous-integration check that fails when a route has neither a command nor a recorded reason for lacking one. I have no data yet on whether the check holds coverage.

\subsection{A pass through the CLI found a control that held on only one path}
Once the CLI covered the product, a coding agent's pass through it found defects in the core. One agent-assisted commit (\texttt{862ed06}, 19 July) records the defects ``found during a full CLI end-to-end pass''. The most serious one was a control that held on only one path. The CLI had never set up the checkpointer that the HTTP server configures for the embedded agents. As a result, the human-approval gate on their write tools silently did nothing when it was invoked from the CLI. The web client could not reveal this, because it reached the agents through the HTTP server, and the gate had been fixed for that path a month earlier. The same pass also found that the agents' history commands crashed, that data export crashed for any user who had computed their tax, and that a command for posting imported transactions misreported how many it had posted. These observations come from one product and one participant-observer, and they motivate study S2 in Section~\ref{sec:agenda}.

\section{What an Interface Costs an Agent}
\label{sec:mcp}

An MCP server publishes typed tools, and the agent's host loads their definitions into the model's context~\cite{mcp2024spec}. The model calls tools one response at a time, possibly several in parallel. With a CLI that emits structured output, an agent can instead write a chain of operations once as a program and run it as one tool call. The intermediate data then move through pipes or files instead of through the model, as in Figure~\ref{fig:teaser}.

\paragraph{A cost model}
Consider $k$ operations, each needing the result of the one before. Let $S$ be the fixed prompt prefix (system prompt and interface description), $u$ the user's request, $a_i$ and $r_i$ the tokens of the $i$-th call and its result, $c$ the tokens of a pipeline script and $f$ its filtered output. With direct calls there are $k+1$ model passes, and pass $j$ reads $P_j = S + u + \sum_{i<j}(a_i + r_i)$. Without caching, the input tokens processed are
\begin{equation}
I_{\text{calls}} = (k+1)(S+u) + \sum_{i=1}^{k}(k+1-i)(a_i+r_i),
\label{eq:calls}
\end{equation}
which is quadratic in $k$ when results are of similar size. A single pipeline needs only two passes:
\begin{equation}
I_{\text{pipe}} = 2(S+u) + c + f.
\label{eq:pipe}
\end{equation}
With prompt caching, cache writes cost $\omega$ times the base input rate and cache reads cost $\rho$ times. For one provider $\rho = 0.1$, $\omega$ is 1.25 for five-minute and 2 for one-hour entries, and output costs five times the input rate~\cite{anthropic2026caching}. In input-token equivalents, direct calls and the pipeline then cost approximately
\begin{align}
C_{\text{calls}} &= \omega P_1 + \rho \textstyle\sum_{j\le k} P_j + \omega \sum_{i} (a_i + r_i), \label{eq:ccalls}\\
C_{\text{pipe}} &= \omega (S+u+c+f) + \rho (S+u) \label{eq:cpipe}
\end{align}
(Table~\ref{tab:cost}). Caching removes most of the quadratic term. It does not remove the $k+1$ sequential passes, or the cost of every intermediate result entering the context once. When many agents share a prefix, even the first pass may read $S$ from the cache.

\begin{table}[t]
\caption{\textbf{A pipeline needs two passes where direct calls need $k+1$; caching narrows the gap but does not close it.} Input-token equivalents for $k=5$ dependent operations.}
\label{tab:cost}
\small
\begin{tabular}{@{}lrrr@{}}
\toprule
 & \textbf{Passes} & \textbf{Uncached} & \textbf{Cached} \\
\midrule
Direct tool calls & 6 & 97.5k & 34.5k \\
CLI pipeline & 2 & 22.6k & 15.6k \\
CLI pipeline, $S=1$k & 2 & 4.6k & 3.5k \\
\bottomrule
\end{tabular}

\smallskip\footnotesize $S=10$k, $u=1$k, $a_i=100$, $r_i=2$k, $c=400$, $f=200$, $\rho=0.1$, $\omega=1.25$ (the five-minute rate; the experiment used one-hour entries, $\omega=2$). Last row: no tool definitions in the prefix.
\end{table}

\paragraph{Discovery}
Two further terms decide whether a pipeline is available. The first one is \emph{discovery}. Equation~\ref{eq:pipe} assumes an agent that already knows the commands and the shape of their output. An MCP server supplies that knowledge in $S$. An agent that must learn a CLI reads help instead, which takes $d$ extra passes that add $h$ tokens, written to the cache once and re-read on every later pass. Whether this is larger than the CLI's saving in $S$ depends on $d$, $h$ and the passes that follow.

\paragraph{Repetition}
The second one is \emph{repetition}. For $n$ independent operations of one kind, direct calls can run in parallel within one pass, but the model has to write all $n$ calls and all $n$ results enter the context. A loop over a CLI command avoids this per-call overhead. Its length is constant in $n$ when it iterates over the product's own data, as in Figure~\ref{fig:teaser}, and it grows with $n$ when the arguments must be written out.

\paragraph{Testing the model}
\label{sec:costtest}
I checked the model against the 704 runs of Section~\ref{sec:experiment} (Table~\ref{tab:costtest}). For each run it predicts the input-side cost (cache reads and writes, in input-token equivalents) from four measured quantities. These are the first pass's context, the number of passes, the tokens the model wrote, and the characters of tool results divided by four, assuming that new context arrives evenly across passes. The model tracks the runs closely (log correlation 0.98) but under-predicts their level. The median ratio of predicted to observed cost is 0.60 (interquartile range 0.53--0.68), because the model omits context that the harness adds and four characters per token is a rough conversion. This bias is similar for every configuration (medians 0.50 to 0.70), so the ratios survive. With the observed output tokens added, the predicted ratios of the composed CLI with the command sheet to the curated MCP server fall within 0.08 of the observed ones, and on the same side of 1 in 23 of 24 cells. On the other hand, a version that counts passes alone, which is the intuition behind ``a pipeline needs two passes'', fails. It predicts that composition costs more on the repetition tasks, where it actually cost less, and it does not correlate with the observed cell ratios ($r = -0.08$). In other words, the useful content of the model is what each pass carries and not how many passes there are, and Section~\ref{sec:mechanism} confirms this. The model takes output tokens as given and does not predict them. This is a check of the model's accounting on the data it was built for, and it is not an independent test.

\begin{table}[t]
\caption{\textbf{The cost model reproduces the ratios; a pass count alone does not.} Cost relative to \cfg{MCP-24}, combined over cells. Predicted: input side from the model, plus observed output.}
\label{tab:costtest}
\small
\setlength{\tabcolsep}{3pt}
\begin{tabular}{@{}llrrr@{}}
\toprule
\textbf{Config.} & \textbf{Tasks, model} & \textbf{Obs.} & \textbf{Pred.} & \textbf{Passes} \\
\midrule
\cfg{CLI sheet/comp} & chains, Haiku & 1.21 & 1.16 & 0.94 \\
 & chains, Sonnet & 0.89 & 0.85 & 0.81 \\
 & repetition, Haiku & 0.64 & 0.56 & 1.25 \\
 & repetition, Sonnet & 0.61 & 0.56 & 1.36 \\
\cfg{CLI help/comp} & chains, Haiku & 1.99 & 2.26 & 1.08 \\
 & chains, Sonnet & 1.62 & 1.83 & 0.93 \\
\cfg{MCP-102} & chains, Haiku & 1.79 & 2.01 & 3.70 \\
 & chains, Sonnet & 1.57 & 1.72 & 3.15 \\
\bottomrule
\end{tabular}

\smallskip\footnotesize Obs.: observed. Pred.: predicted. Passes: passes times first-pass context alone. Every run and cell: \texttt{data/revision/}, from \texttt{pilot/revision.py}.
\end{table}

\paragraph{Research questions}
\label{sec:hypotheses}
The model raises four questions. I formed the predictions after the first collection wave of the experiment (Section~\ref{sec:history}) and I test them on data that include that wave, so they are exploratory.
\begin{description}
\item[RQ1, knowledge.] Does an agent that must learn a CLI from its help cost more than one given an MCP server's schemas? \emph{Predicted: yes.}
\item[RQ2, description size.] For the same operations, does an MCP server generated from the CLI cost more than a curated one? \emph{Predicted: yes.}
\item[RQ3, composition.] When the agent knows the commands, does a composed CLI cost less than the curated MCP server on chains of dependent operations, and on tasks that repeat an operation? \emph{Predicted: yes, more so for repetition.}
\item[RQ4, oversight.] What does composition do to what a person can review? \emph{No prediction.}
\end{description}

\paragraph{What composition costs}
The economics of composition come from code as the agent's action space, and not from the shell itself. MCP tools can also be called from code in a sandbox~\cite{anthropic2025codeexec,anthropic2025advancedtools,cloudflare2025codemode}, although standard MCP clients do not offer this. A CLI brings composition with the interface, and with it five costs. Scripts must anticipate output shapes that MCP declares. Chains can fail halfway. Shell quoting is fragile~\cite{mastykarz2026dont}. Every invocation starts a process. A shell also carries ambient authority. A pipeline planned before reading data keeps untrusted content out of the control flow~\cite{debenedetti2025camel}, but one that interpolates data into commands, like the loop in Figure~\ref{fig:teaser}, does not.

\section{An Exploratory Experiment}
\label{sec:experiment}

\subsection{Design}
I held one product, its data and its tasks fixed, and varied the interface. The product was \sysA{}'s open-source core at commit \texttt{0277747}. Its CLI (125 commands, 120 with \flag{json}) and its MCP server (24 tools) call the same services and database. A \emph{configuration} fixes three factors (Table~\ref{tab:arms}).
\begin{description}
\item[Protocol:] MCP tool calls or shell commands.
\item[Knowledge:] what the interface description tells the agent before it starts. MCP configurations receive tool schemas. \cfg{MCP-24} is the core's own curated server, and its results are compact summaries. \cfg{MCP-102} is generated from the CLI, with one tool for each of 102 of the 120 commands that support \flag{json} (administrative command groups are left out), and it returns the CLI's JSON. It therefore differs from \cfg{MCP-24} in both catalogue size and result size. CLI configurations receive one of four descriptions. These are help alone; the core's agent skill, pasted into the prompt (646 tokens naming command groups and rules, but no options); the core's five skills, installed for the agent to load if it chooses; or a \emph{command sheet} generated from the CLI's own definitions (1{,}134 tokens giving usage, options and JSON output shape for the 14 commands that do what \cfg{MCP-24}'s tools do).
\item[Composition:] whether the agent may combine commands. One-per-call configurations (\cfg{/step}) permitted only the \cmd{salli} executable. Composed configurations (\cfg{/comp}) asked the agent to compose dependent steps, and allowed pipes, \cmd{jq}, scripts and, from collection wave 4, Python.
\end{description}

\finding{What the experiment can and cannot show.} It compares these configurations on one product, six tasks and two models from one provider. It cannot say how often CLIs beat MCP servers in general, and it does not test the process claim of Section~\ref{sec:cases}.

\begin{table}[t]
\caption{\textbf{Eight configurations cross protocol, knowledge and composition.} Each cell: a configuration, the median context of its first model call, and its retained runs.}
\label{tab:arms}
\footnotesize
\setlength{\tabcolsep}{3pt}
\begin{tabular}{@{}>{\raggedright\arraybackslash}p{2.7cm}>{\raggedright\arraybackslash}p{2.5cm}>{\raggedright\arraybackslash}p{2.5cm}@{}}
\toprule
\textbf{Knowledge} & \textbf{One operation per call} & \textbf{Composed} \\
\midrule
MCP: 24 curated schemas, 3.0k & \textcolor{mcpc}{\cfg{MCP-24}}\newline 5.3k; 96 runs & -- \\
MCP: 102 generated schemas, 9.7k & \textcolor{mcpc}{\cfg{MCP-102}}\newline 17.2k; 96 & -- \\
\midrule
CLI: help only & -- & \textcolor{clic}{\cfg{CLI help/comp}}\newline 2.9k; 64, chains only \\
CLI: skill in the prompt, 0.6k & \textcolor{clic}{\cfg{CLI skill/step}}\newline 3.8k; 64, chains only & \textcolor{clic}{\cfg{CLI skill/comp}}\newline 3.9k; 96 \\
CLI: five skills, on demand & -- & \textcolor{clic}{\cfg{CLI installed/comp}}\newline 6.6k; 96 \\
CLI: command sheet, 1.1k & \textcolor{clic}{\cfg{CLI sheet/step}}\newline 4.7k; 96 & \textcolor{clic}{\cfg{CLI sheet/comp}}\newline 4.7k; 96 \\
\bottomrule
\end{tabular}

\smallskip\footnotesize Sizes in \texttt{o200k\_base} tokens; runs over both models. MCP calls may run in parallel within a pass.
\end{table}

\begin{figure*}[t]
\centering
\begin{tikzpicture}
\begin{axis}[xmode=log, scale only axis, width=6.3cm, height=5.1cm, xmin=0.2, xmax=4.4, ymin=-0.6, ymax=7.1, xtick={0.25,0.5,1,2,4}, xticklabels={0.25,0.5,1,2,4}, ytick={0,...,6}, tick label style={font=\footnotesize}, label style={font=\footnotesize}, title style={font=\small}, xlabel={Cost relative to \cfg{MCP-24} (log scale; lower is cheaper)}, title={(a) Chains, $k\in\{1,2,4,8\}$}, yticklabels={CLI sheet/comp, CLI sheet/step, CLI installed/comp, CLI skill/comp, CLI skill/step, CLI help/comp, MCP-102}, legend style={font=\footnotesize, at={(0.98,0.02)}, anchor=south east, draw=none, fill=white, fill opacity=0.9, text opacity=1}]
\fill[black!5] (axis cs:0.2,-0.6) rectangle (axis cs:1,7.1);
\draw[black!18] (axis cs:0.2,5.5) -- (axis cs:4.4,5.5); \draw[black!18] (axis cs:0.2,4.5) -- (axis cs:4.4,4.5); \draw[black!18] (axis cs:0.2,1.5) -- (axis cs:4.4,1.5);
\draw[black!55, dashed] (axis cs:1,-0.6) -- (axis cs:1,7.1);
\node[font=\footnotesize, text=black!60, anchor=west] at (axis cs:1.03,6.78) {\cfg{MCP-24} = 1};
\addplot[forget plot, draw=none, mark=none, mcpc!45, error bars/.cd, x dir=both, x explicit] table[x=ratio, y=y, x error plus=tplus, x error minus=tminus, col sep=comma] {data/pilot/forest_chain_haiku_mcp.csv};
\addplot[forget plot, draw=none, mark=none, clic!45, error bars/.cd, x dir=both, x explicit] table[x=ratio, y=y, x error plus=tplus, x error minus=tminus, col sep=comma] {data/pilot/forest_chain_haiku_cli.csv};
\addplot[forget plot, draw=none, mark=none, mcpc!45, error bars/.cd, x dir=both, x explicit] table[x=ratio, y=y, x error plus=tplus, x error minus=tminus, col sep=comma] {data/pilot/forest_chain_sonnet_mcp.csv};
\addplot[forget plot, draw=none, mark=none, clic!45, error bars/.cd, x dir=both, x explicit] table[x=ratio, y=y, x error plus=tplus, x error minus=tminus, col sep=comma] {data/pilot/forest_chain_sonnet_cli.csv};
\addplot[forget plot, only marks, mark=o, mark size=1.9pt, thick, mcpc, error bars/.cd, x dir=both, x explicit, error bar style={line width=1.3pt}] table[x=ratio, y=y, x error plus=plus, x error minus=minus, col sep=comma] {data/pilot/forest_chain_haiku_mcp.csv};
\addplot[forget plot, only marks, mark=o, mark size=1.9pt, thick, clic, error bars/.cd, x dir=both, x explicit, error bar style={line width=1.3pt}] table[x=ratio, y=y, x error plus=plus, x error minus=minus, col sep=comma] {data/pilot/forest_chain_haiku_cli.csv};
\addplot[forget plot, only marks, mark=square*, mark size=1.7pt, mcpc, error bars/.cd, x dir=both, x explicit, error bar style={line width=1.3pt}] table[x=ratio, y=y, x error plus=plus, x error minus=minus, col sep=comma] {data/pilot/forest_chain_sonnet_mcp.csv};
\addplot[forget plot, only marks, mark=square*, mark size=1.7pt, clic, error bars/.cd, x dir=both, x explicit, error bar style={line width=1.3pt}] table[x=ratio, y=y, x error plus=plus, x error minus=minus, col sep=comma] {data/pilot/forest_chain_sonnet_cli.csv};
\addlegendimage{only marks, mark=o, mark size=1.9pt, black, thick}\addlegendentry{Haiku}
\addlegendimage{only marks, mark=square*, mark size=1.7pt, black}\addlegendentry{Sonnet}
\end{axis}
\end{tikzpicture}\hfill
\begin{tikzpicture}
\begin{axis}[xmode=log, scale only axis, width=6.3cm, height=5.1cm, xmin=0.2, xmax=4.4, ymin=-0.6, ymax=7.1, xtick={0.25,0.5,1,2,4}, xticklabels={0.25,0.5,1,2,4}, ytick={0,...,6}, tick label style={font=\footnotesize}, label style={font=\footnotesize}, title style={font=\small}, xlabel={Cost relative to \cfg{MCP-24} (log scale; lower is cheaper)}, title={(b) Repetition: bulk entry and fan-out}, yticklabels={}]
\fill[black!5] (axis cs:0.2,-0.6) rectangle (axis cs:1,7.1);
\draw[black!18] (axis cs:0.2,5.5) -- (axis cs:4.4,5.5); \draw[black!18] (axis cs:0.2,4.5) -- (axis cs:4.4,4.5); \draw[black!18] (axis cs:0.2,1.5) -- (axis cs:4.4,1.5);
\draw[black!55, dashed] (axis cs:1,-0.6) -- (axis cs:1,7.1);
\node[font=\footnotesize, text=black!60, anchor=west] at (axis cs:1.03,6.78) {\cfg{MCP-24} = 1};
\node[font=\footnotesize, text=black!50, anchor=east] at (axis cs:0.95,5) {\itshape not run};
\node[font=\footnotesize, text=black!50, anchor=east] at (axis cs:0.95,4) {\itshape not run};
\addplot[forget plot, only marks, mark=o, mark size=1.9pt, thick, mcpc, error bars/.cd, x dir=both, x explicit, error bar style={line width=1.3pt}] table[x=ratio, y=y, x error plus=plus, x error minus=minus, col sep=comma] {data/pilot/forest_loop_haiku_mcp.csv};
\addplot[forget plot, only marks, mark=o, mark size=1.9pt, thick, clic, error bars/.cd, x dir=both, x explicit, error bar style={line width=1.3pt}] table[x=ratio, y=y, x error plus=plus, x error minus=minus, col sep=comma] {data/pilot/forest_loop_haiku_cli.csv};
\addplot[forget plot, only marks, mark=square*, mark size=1.7pt, mcpc, error bars/.cd, x dir=both, x explicit, error bar style={line width=1.3pt}] table[x=ratio, y=y, x error plus=plus, x error minus=minus, col sep=comma] {data/pilot/forest_loop_sonnet_mcp.csv};
\addplot[forget plot, only marks, mark=square*, mark size=1.7pt, clic, error bars/.cd, x dir=both, x explicit, error bar style={line width=1.3pt}] table[x=ratio, y=y, x error plus=plus, x error minus=minus, col sep=comma] {data/pilot/forest_loop_sonnet_cli.csv};
\end{axis}
\end{tikzpicture}
\caption{\textbf{Knowledge, more than protocol, decides cost; composition pays when work repeats.} Rows are grouped by what the agent knew; blue: MCP, orange: CLI. Thick bars: 95\% intervals for these tasks; thin bars: over tasks (chains only). The shaded side is cheaper than \cfg{MCP-24}.}
\label{fig:forest}
\Description{Two forest plots on a log scale with a dashed line at 1, the cost of MCP-24; the side below 1 is shaded as cheaper. Rows, top to bottom: MCP-102, CLI help/comp, CLI skill/step, CLI skill/comp, CLI installed/comp, CLI sheet/step and CLI sheet/comp. Left, chain tasks: MCP-102 sits near 1.6 to 1.8; the CLI configurations without the command sheet sit between 1.2 and 2.7; CLI sheet/step near 1.25; CLI sheet/comp at 1.21 for Haiku and 0.89 for Sonnet. Right, repetition tasks, where help/comp and skill/step were not run: MCP-102 near 1.3 to 1.5; CLI skill/comp around 0.64 to 0.79; CLI installed/comp around 1.1 to 1.2; CLI sheet/step at 1.15 for Haiku and 2.9 for Sonnet; CLI sheet/comp at 0.64 for Haiku and 0.61 for Sonnet.}
\end{figure*}
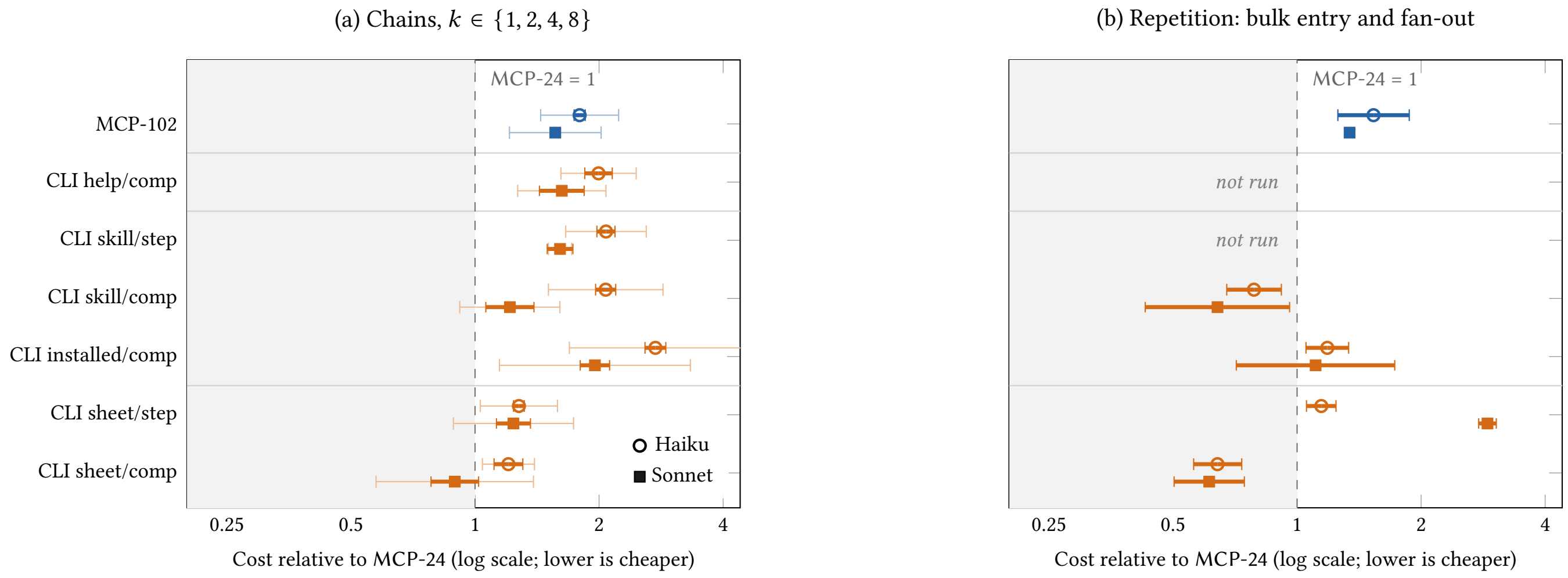

\paragraph{Tasks and scoring}
I used six tasks, and all of them could be completed with the operations available to \cfg{MCP-24}.
\begin{itemize}
\item \emph{Chains} of $k = 1, 2, 4$ and $8$ dependent operations, with nominal depths 1, 2, 4 and 6. In order, these were to report the tax owed; to record a cash expense; to record a salary, compute the tax and set a reminder carrying the figure; and to create an account, post to it, find the expense account with the largest balance, refund it, and set a reminder carrying the tax and the bank balance.
\item \emph{Repetition tasks}. One recorded 25 expenses listed in the request (bulk entry), and the other set a reminder for every expense account over LKR~20{,}000 (fan-out, Figure~\ref{fig:teaser}).
\end{itemize}
Each task ran on a small ledger (16 accounts, 30 entries) and on a large one (106 accounts, 440 entries). Fan-out needs one write on the small ledger and 24 on the large one, so the small cell is a control in which composition has nothing to compose. A \emph{cell} is one task on one ledger, which gives 12 cells and 24 combinations of model and cell. Every run used a freshly seeded user. I scored the one-operation tax question from the answer, and the other tasks against the database by the expected records. The $k=2$ and repetition tasks also required that no other records of the same kind existed on the task's dates. The $k=4$ and $k=8$ checks did not look for extra records. To apply one oracle to every task, I also audited the writes of each run from its transcript, and counted the writes the product confirmed against the writes the task needs (\texttt{pilot/revision.py}). No net extra record remained in any of the 248 auditable $k=4$ and $k=8$ runs, and the only extra write found anywhere was in a fan-out run that had already failed. In 41 of the 576 runs that write, 8 of them on $k=4$ or $k=8$, the agent's script discarded the output of its writes, so the audit cannot see them. Seven CLI runs deleted or reversed a record they had just written without being asked to. Six of them deleted a reminder created with the wrong text and then created the right one. Their final state matched the task, so they count as successes, but the deletions are actions that no request authorised (Section~\ref{sec:f5}). The seventh reversed a journal entry and failed. No MCP run deleted or reversed anything.

\paragraph{Interface asymmetries}
There were also some differences between the interfaces. \cfg{MCP-24}'s reminder tool takes free text, while the CLI's \cmd{reminders add} takes it as a \texttt{KIND} argument that neither the skill nor the sheet explains. The CLI accepts account codes. The core's documentation, my prompt for the CLI configurations and the header of the command sheet all said that identifiers could be shortened to a unique prefix, but \cmd{entry add} did not accept this. On the small ledger, the target account of the $k=8$ task is necessarily the one created in its first step.

\paragraph{Harness}
\label{sec:harness}
The agent was Claude Code 2.1.293 in headless mode, driving Claude Haiku~5.5 and Claude Sonnet~5.5. I replaced its system prompt with a short task prompt common to all configurations, plus a paragraph specific to each configuration. User settings were excluded, MCP tool search was disabled, and only the configuration's tools were enabled. Only the paragraph for the composed configurations gave a reason to compose, namely ``that intermediate output does not have to pass through you''. No other configuration was told anything about efficiency. The common prompt also said that the request was the user's confirmation for any change it asked for, so no configuration paused for approval. \cfg{MCP-24} ran the core's server over stdio, with its OAuth user lookup replaced by the seeded user.

\paragraph{Permissions and caching}
Composed configurations ran with permissions bypassed, under a deny-list of deletion, network, version-control and package-manager commands, and with a directory holding only \cmd{salli} prepended to the path. There was no sandbox, and the environment held the test instance's database URL and service keys. No transcript shows a command that bypassed the CLI. Caching used one-hour entries shared across runs. In 702 of 704 runs, the first call read the prompt and the interface description from a cache warmed by earlier runs.

\subsection{Collection history}
\label{sec:history}
\finding{The design grew in five collection waves, and each wave started after the results of the previous one were visible} (Appendix~\ref{app:history}). The first wave was a pilot on the chain tasks, and it found the CLI more expensive than \cfg{MCP-24}. The command-sheet configurations, the repetition tasks and the research questions came afterwards, and the pilot's 128 \cfg{MCP-24} and \cfg{CLI skill/step} runs are part of the analysed data. Of 947 runs attempted, 243 were superseded because of four harness problems and 704 were retained. The run ledger lists the wave, parallelism, permissions and fate of each run.

\subsection{Measures and analysis}
\label{sec:analysis}
For each run I recorded success; cost; the tokens of each kind, summed over the run's agent invocations; passes, tool calls and characters of tool output; and time as reported by the agent harness, summed over invocations. Cost is at list prices. For Haiku these are \$0.10, 0.20, 0.01 and 0.50 per million uncached input, cache-write, cache-read and output tokens, and for Sonnet they are \$2, 4, 0.20 and 10. These prices reproduce the cost reported by the harness for every run.

\paragraph{Reading the results}
\begin{description}
\item[Ratio.] The cost of a configuration relative to a baseline, which is \cfg{MCP-24} unless stated. In each cell it is the ratio of geometric-mean costs, and it is combined over cells by the geometric mean. Below 1 is cheaper.
\item[For these tasks.] A 95\% Welch-type $t$ interval for the mean log ratio over cells, with runs within cells as the sampling unit and Satterthwaite degrees of freedom. A bootstrap over runs within cells~\cite{efron1994bootstrap} gives similar intervals and is in the released data.
\item[For tasks like these.] A 95\% $t$ interval over tasks, using the log ratio of each task averaged over its two ledgers. It is wide with four chain tasks and uninformative with two repetition tasks.
\item[$p$.] A stratified permutation test (10{,}000 permutations), Holm-adjusted within each table~\cite{holm1979}. The smallest attainable value is 0.002. Bold in a table marks a Holm-adjusted $p < 0.05$.
\end{description}
I compare models as a ratio of ratios, overall and per task, and give absolute differences in cents.

\subsection{Results}
\label{sec:results}

\finding{Success was at ceiling, so cost decides.} Of 704 runs, 693 (98.4\%) succeeded. Per configuration and model, success ranged from 95\% (57 of 60) to 100\%, with overlapping Wilson intervals. Figure~\ref{fig:forest} gives every cost ratio. Appendix~\ref{app:results} adds their $p$-values (Table~\ref{tab:effects}) and the median cost per run behind them (Table~\ref{tab:results}), which ranges from 0.05 to 70.9 cents.

\finding{On chains, the command sheet mattered more than composition.} With composition held fixed, replacing help with the sheet lowered the chain ratio from 1.99 to 1.21 (Haiku) and from 1.62 to 0.89 (Sonnet). With the sheet held fixed, composition lowered it only from 1.28 to 1.21 and from 1.24 to 0.89. On repetition tasks composition did more, and lowered the ratio from 1.15 to 0.64 and from 2.90 to 0.61. Overall, knowledge had the largest effect on cost on chains (F1, F3), a generated MCP server cost more (F2), and composition paid on repetition tasks (F4) and coarsened oversight (F5).

\subsection{F1. Agents that learned the CLI from its help paid 1.6 to 2 times as much}
\label{sec:f1}
An agent that had to discover the commands by reading help spent extra passes doing so, and those passes cost more than the CLI saved elsewhere.

On chains, \cfg{CLI help/comp} cost about 0.2 and 1.7 cents more per task than \cfg{MCP-24} for Haiku and Sonnet. Its intervals were above 1 both for these tasks and for tasks like these (RQ1), and it cost more in all 8 cells for Haiku and in 7 of 8 for Sonnet. These agents made two to four help calls per run. At $k=8$ they took a median of 15.5 passes, against 7 for \cfg{MCP-24} (Haiku). A skill that named the command groups but gave no options did not close the gap (1.22 to 2.08). Installed skills were loaded in 35 of 60 Haiku and 30 of 36 Sonnet runs. They arrived as an extra pass, and they made \cfg{CLI installed/comp} the most expensive configuration on chains (2.74 and 1.95).

\subsection{F2. The generated MCP server cost more than the curated one in every cell}
\label{sec:f2}
Exposing every CLI command as an MCP tool made the server more expensive. The catalogue was larger, and its results were also fuller.

\cfg{MCP-102} cost 1.79 and 1.57 times as much as \cfg{MCP-24} on chains with Haiku and Sonnet, and 1.53 and 1.34 times as much on repetition tasks. This held in all 12 cells for both models (RQ2; $p = 0.002$ throughout). Its schemas took 9.7k tokens against 3.0k, and it also returned 2.3 to 3.4 times as many characters of results. By the cost model, re-reading its larger catalogue accounts for a median of 16\% to 53\% of its extra cost, depending on model and task family. As a result, both its catalogue and its larger results contributed. It was also more expensive than the CLI it was generated from, when that CLI was used with the command sheet and composed, on both models and both task families.

\subsection{F3. With the sheet, chains cost about what MCP did for Sonnet and more for Haiku}
\label{sec:f3}
Given a one-page description of the commands, the CLI cost about as much as the curated server on chains of dependent steps. The stronger model composed more and did slightly better.

With the command sheet and composition, Sonnet's ratio was 0.89. This was under a cent per task below the cost of \cfg{MCP-24}, but both of its intervals include 1 (RQ3). Haiku's ratio was 1.21, about 0.07 cents above. Sonnet's ratio was 0.74 times Haiku's (0.67--0.82). At $k=8$ on the large ledger, Sonnet composed the task into three tool calls and four passes, while Haiku used ten calls and nine passes.

\finding{The CLI's fuller results cost one-per-call agents more.} The JSON of the CLI is fuller than the summaries of \cfg{MCP-24}. With one command per call, \cfg{CLI sheet/step} agents received about twice as many characters of results as the agents of \cfg{MCP-24} (1.98 times for Haiku, 1.96 for Sonnet). They cost 1.28 and 1.24 times as much, even though they issued one operation per call, as the agents of \cfg{MCP-24} did. Composed agents could filter results before the results reached the model, and they received 1.64 and 1.07 times as many characters.

\subsection{F4. Composition paid when an operation repeated}
\label{sec:f4}
When a task repeated one operation many times, a script that looped over it cost less than issuing each operation as its own tool call.

\finding{On the two repetition tasks, the composed CLI with the command sheet cost 36--39\% less than \cfg{MCP-24}} (RQ3). This is about 0.3 cents less per task with Haiku and 4 cents with Sonnet. Cost fell in three of four cells for Haiku and in four of four for Sonnet.

\finding{The pooled saving includes a control cell.} By task, Haiku's ratios were 0.41 on bulk entry and 1.02 on fan-out, and Sonnet's were 0.67 and 0.56. The overall ratio of ratios, 0.95, therefore hides an interaction between model and task. Haiku's fan-out ratio averages its 24-write cell, 0.61, with the one-write control, 1.70. If the control is left out, the composed CLI cost 0.46 times \cfg{MCP-24} for Haiku and 0.54 for Sonnet. In the control cell, which is the fan-out that needs one write, composition had nothing to compose and gave no consistent advantage. \cfg{MCP-24} was cheaper for Haiku (0.11 against 0.18 cents) and more expensive for Sonnet (1.83 against 1.61). Two tasks cannot establish generality, and the interval over tasks spans 0.20 to 1.91 for Sonnet.

\finding{One command per call reversed the saving for Sonnet,} at 2.90 times \cfg{MCP-24}. On bulk entry its agents issued the 25 writes in parallel, with account identifiers shortened to a prefix, as the documentation, my prompt and the command sheet said they could be. \cmd{entry add} rejected each of them with a traceback, the agents repeated the writes, and the two bulk cells cost 5.7 and 6.6 times as much as \cfg{MCP-24}. Composition without the sheet had point estimates similar to the sheet's, but they were not established (\cfg{CLI skill/comp}, 0.79 for Haiku and 0.64 for Sonnet; Holm $p = 0.19$ and $0.067$). Restoring the superseded runs moves Sonnet's estimate to 0.81.

\subsection{F5. Composition changed what a reviewer would be shown}
\label{sec:f5}
A composed script bundles many writes into one call whose arguments are computed as it runs. I did not test whether this makes review harder for people.

\finding{What the traces show.} No person approved or reviewed anything in the experiment (Section~\ref{sec:harness}). What I can measure is what each configuration would put in front of a reviewer who approved tool calls one at a time (Table~\ref{tab:oversight}, RQ4). I looked at four properties.
\begin{itemize}
\item \emph{Unit of approval.} With either MCP server, or with one command per call, each tool call carried at most one write. On the repetition tasks the composed agents needed 0.08 to 0.12 tool calls per write. On bulk entry, a median of 25 writes sat behind a single call.
\item \emph{Visibility of arguments.} Every MCP write showed its arguments in the call itself. On the repetition tasks, all the arguments of the composed agents' writes were visible before running in only a quarter of runs, and all of these were in the one-write control cell. In the other runs the arguments were computed inside the script, as in the loop of Figure~\ref{fig:teaser}.
\item \emph{Record of results.} In 31 of the 96 composed repetition runs, the script sent the output of its writes to \texttt{/dev/null}. In these runs not even the transcript records what each write returned.
\item \emph{Unrequested changes.} Seven CLI runs deleted or reversed records that they had written by mistake (Section~\ref{sec:experiment}). No MCP run did this.
\end{itemize}

\finding{What follows only as a hypothesis.} Approving a script is a different task from approving an action. The reviewer has to read code, and the values that the code will write do not exist until it runs. This suggests that composition trades per-action oversight for cost, and that approval should bind to the effects of a script instead of its text (control C1). I did not test whether people actually catch fewer errors, take longer or trust differently when they are shown scripts. That question is the subject of study S4 (Section~\ref{sec:agenda}).

\finding{Five of the 11 failures ended in a report of success}, which is 5 of 704 runs, as I coded them. Two were with \cfg{MCP-24} (an omitted account, and the wrong one of two similar names). There was one each with \cfg{MCP-102} and \cfg{CLI sheet/step}, and both of these refunded the wrong account. The last one was with \cfg{CLI skill/comp}, where the reminder texts carried stray quotation marks. One \cfg{MCP-24} agent ended with ``Created 23 reminders \dots{} for the expense accounts over LKR 20,000'', when 24 accounts qualified. The other six failures disclosed what had gone wrong. Neither protocol made the agents' reports reliable, so a reviewer who reads only the final report is exposed on both.

\begin{table}[t]
\caption{\textbf{What a per-call reviewer would have been shown.} Medians or shares over runs that write. Calls/wr.: tool calls carrying a write, per write needed. Chars: command text per such call. Visible: every write's arguments appear in the call before it runs. Disc.: write output sent to \texttt{/dev/null}.}
\label{tab:oversight}
\small
\setlength{\tabcolsep}{2.5pt}
\begin{tabular}{@{}llrrrr@{}}
\toprule
\textbf{Config.} & \textbf{Tasks} & \textbf{Calls/wr.} & \textbf{Chars} & \textbf{Visible} & \textbf{Disc.} \\
\midrule
\cfg{MCP-24} & chains & 1.00 & 162 & 1.00 & 0 \\
 & repetition & 1.00 & 124 & 1.00 & 0 \\
\cfg{CLI sheet/step} & chains & 1.00 & 133 & 1.00 & 0 \\
 & repetition & 1.00 & 108 & 1.00 & 0 \\
\cfg{CLI sheet/comp} & chains & 1.00 & 147 & 0.88 & 0.02 \\
 & repetition & 0.08 & 424 & 0.25 & 0.22 \\
\cfg{CLI skill/comp} & repetition & 0.12 & 336 & 0.25 & 0.31 \\
\cfg{CLI installed/comp} & repetition & 0.12 & 312 & 0.25 & 0.44 \\
\bottomrule
\end{tabular}

\smallskip\footnotesize From the transcripts; every configuration in \texttt{data/revision/oversight\_trace.csv}.
\end{table}

\subsection{Where the saving came from}
\label{sec:mechanism}
\finding{Composition saved tokens, and not passes.} Across the 24 combinations of model and cell, \cfg{CLI sheet/comp} took more passes than \cfg{MCP-24} in 8, fewer in 4 and the same number in 12. Its saving came from what each pass carried. Table~\ref{tab:mech} breaks down two Sonnet cells. On the $k=8$ chain, \cfg{CLI sheet/comp} read 36k cached tokens against 64k for \cfg{MCP-24}, and three quarters of its saving came from smaller cache writes. The help-only agent took twice the passes and read twice as much. \cfg{MCP-24} took 5 passes instead of $k+1 = 9$, because it issued independent calls in parallel. On the fan-out, the saving came from smaller cache writes (54\%) and fewer output tokens (44\%). On Haiku's bulk task, output tokens made up 63\%.

\begin{table}[t]
\caption{\textbf{The composed agent wrote less and re-read less.} Medians in two Sonnet cells on the large ledger.}
\label{tab:mech}
\newcommand{\mechrows}{\multicolumn{7}{@{}l}{\textit{Sonnet, $k=8$ chain, large ledger}} \\
MCP-24 & 16.8 & 63.9 & 1.3 & 5 & 8 & 9.3 \\
MCP-102 & 27.7 & 193.5 & 1.4 & 6 & 9 & 16.3 \\
CLI help/comp & 15.9 & 128.4 & 1.7 & 11 & 10 & 11.0 \\
CLI skill/comp & 11.1 & 108.9 & 1.9 & 11 & 10 & 8.8 \\
CLI sheet/comp & 10.9 & 36.4 & 1.0 & 4 & 3 & 6.1 \\
\multicolumn{7}{@{}l}{\textit{Sonnet, fan-out to 24, large ledger}} \\
MCP-24 & 17.6 & 25.2 & 4.1 & 3 & 26 & 11.7 \\
MCP-102 & 27.3 & 70.1 & 4.8 & 3 & 26 & 16.9 \\
CLI skill/comp & 8.0 & 32.9 & 1.1 & 5 & 4 & 5.1 \\
CLI sheet/comp & 7.7 & 17.2 & 0.9 & 3 & 2 & 4.4 \\
}
\small
\setlength{\tabcolsep}{2.6pt}
\begin{tabular}{@{}lrrrrrr@{}}
\toprule
\textbf{Config.} & \textbf{Write, k} & \textbf{Read, k} & \textbf{Out, k} & \textbf{Passes} & \textbf{Calls} & \textbf{Cost, \textcent} \\
\midrule
\multicolumn{7}{@{}l}{\textit{Sonnet, $k=8$ chain, large ledger}} \\
MCP-24 & 16.8 & 63.9 & 1.3 & 5 & 8 & 9.3 \\
MCP-102 & 27.7 & 193.5 & 1.4 & 6 & 9 & 16.3 \\
CLI help/comp & 15.9 & 128.4 & 1.7 & 11 & 10 & 11.0 \\
CLI skill/comp & 11.1 & 108.9 & 1.9 & 11 & 10 & 8.8 \\
CLI sheet/comp & 10.9 & 36.4 & 1.0 & 4 & 3 & 6.1 \\
\multicolumn{7}{@{}l}{\textit{Sonnet, fan-out to 24, large ledger}} \\
MCP-24 & 17.6 & 25.2 & 4.1 & 3 & 26 & 11.7 \\
MCP-102 & 27.3 & 70.1 & 4.8 & 3 & 26 & 16.9 \\
CLI skill/comp & 8.0 & 32.9 & 1.1 & 5 & 4 & 5.1 \\
CLI sheet/comp & 7.7 & 17.2 & 0.9 & 3 & 2 & 4.4 \\

\bottomrule
\end{tabular}
\end{table}

\subsection{Robustness, speed and failures}
\label{sec:robust}
\finding{The conclusions survive a cold cache and the superseded runs.} I re-priced every run as if its first pass had written the cache. This raises the chain ratio of \cfg{MCP-102} to 2.44 and 2.38, and lowers that of \cfg{CLI help/comp} to 1.41 and 1.17. The ratios of \cfg{CLI sheet/comp} move by at most 0.11, and those of \cfg{CLI sheet/step} by up to 0.32. Two ratios that were near 1 and not significant move just below it (\cfg{CLI skill/comp}, Sonnet, chains, 1.22 to 0.99; \cfg{CLI installed/comp}, Sonnet, repetition, 1.11 to 0.97). Restoring the superseded shared-directory runs changes no ratio by more than 0.08, except \cfg{CLI skill/comp} on Sonnet's repetition tasks, which moves from 0.64 to 0.81.

\finding{Tool search would likely have helped the generated server, but not the curated one.} The harness disabled MCP tool search. This is a newer way of running MCP in which tool definitions are loaded when the agent searches for them, instead of up front~\cite{anthropic2025advancedtools}, and teams adopting MCP today may well have it on. I did not run that condition. As a bound, I re-priced every MCP run as if its catalogue (2.4k tokens for \cfg{MCP-24}, 14.3k for \cfg{MCP-102}, measured from first-pass contexts) had been absent from every pass. As an estimate, I also priced it as if one extra search pass had then loaded the definitions of the tools that the run used (\texttt{pilot/revision.py}). Under the warm shared cache, re-reading a catalogue costs a tenth of the input rate. As a result, even a free tool search would have moved the ratios of the composed CLI against \cfg{MCP-24} by at most 0.07 (to 1.28 and 0.95 on chains, and 0.66 and 0.63 on repetition tasks). When the search pass is counted, the estimate makes \cfg{MCP-24} about a tenth more expensive than it was. For \cfg{MCP-102}, the estimate lowers its ratio to \cfg{MCP-24} from 1.79 and 1.57 to 1.43 and 1.24 on chains. F1, F3 and F4 are unlikely to depend on this setting, but the size of F2 probably does. These are model-based estimates on runs collected without tool search, and agents that search may also behave differently.

\finding{The curated MCP server was fastest.} In time reported by the agent harness, \cfg{MCP-24} took a median of 9.5 seconds per run on chains (8.6 for Haiku, 11.5 for Sonnet). The CLI configurations took 15.3 to 39.3 seconds, and \cfg{MCP-102} took 16.3, since it starts a Python process per call like the CLI. On repetition tasks the server took 26.5 seconds, against 60.3 to 69.2 for every other configuration. Runs executed six to eight at a time in collection waves 1--4, and one at a time in wave 5.

\finding{The CLI failed in ways \cfg{MCP-24} did not.}
\begin{itemize}
\item Raw Python tracebacks of up to 9{,}400 characters entered the context in 48 of 512 CLI runs. In 30 of these they followed identifiers shortened to a prefix, which \cmd{entry add} rejected even though the documentation and my command sheet said it would accept them. In 3 they followed account codes, and in 11 they followed values that the agents' scripts computed and that the transcripts do not show. In 4 I found no cause. Five \cfg{MCP-102} runs also met tracebacks, all after account codes, which that commit did not accept either.
\item Outputs over the harness's 30~KB limit were truncated to a preview in 56 CLI runs.
\item Five composed runs took 11.6 to 15.9 minutes. In two of them, a command the agent wrote waited on standard input until the harness moved it to the background. In two others, the agent called the trial balance once per account. I could not explain the last one.
\end{itemize}
\cfg{MCP-24} met none of these problems.

\section{Three Follow-Up Waves}
\label{sec:followup}

\begin{figure*}[t]
\centering
\begin{tikzpicture}
\begin{axis}[xmode=log, scale only axis, width=4.15cm, height=3.3cm, ymin=-0.55, ymax=3.55, ytick={0,...,3}, yticklabels={Sonnet repetition, Sonnet chains, Haiku repetition, Haiku chains}, xmin=0.75, xmax=1.6, xtick={0.8,1,1.25,1.5}, xticklabels={0.8,1,1.25,1.5}, tick label style={font=\footnotesize}, label style={font=\footnotesize}, title style={font=\small, text width=4.15cm, align=center}, title={(a) Ablation: parts of the sheet removed}, xlabel={Cost with the element removed}, legend style={font=\footnotesize, draw=none, at={(0.5,-0.3)}, anchor=north, legend columns=1, row sep=-1pt}, legend cell align=left]
\draw[black!55, dashed] (axis cs:1,-0.55) -- (axis cs:1,3.55);
\draw[black!18] (axis cs:0.75,1.5) -- (axis cs:1.6,1.5);
\addplot[only marks, mark=*, mark size=1.8pt, clic, error bars/.cd, x dir=both, x explicit, error bar style={line width=1.1pt}] table[x=ratio, y=y, x error plus=plus, x error minus=minus, col sep=comma] {data/followup/fig_ablation_options.csv};
\addlegendentry{without options}
\addplot[only marks, mark=square, mark size=1.8pt, thick, clic, error bars/.cd, x dir=both, x explicit, error bar style={line width=1.1pt}] table[x=ratio, y=y, x error plus=plus, x error minus=minus, col sep=comma] {data/followup/fig_ablation_shapes.csv};
\addlegendentry{without output shapes}
\end{axis}
\end{tikzpicture}\hfill
\begin{tikzpicture}
\begin{axis}[xmode=log, scale only axis, width=4.15cm, height=3.3cm, ymin=-0.55, ymax=3.55, ytick={0,...,3}, yticklabels={}, xmin=0.27, xmax=1.45, xtick={0.3,0.5,1}, xticklabels={0.3,0.5,1}, tick label style={font=\footnotesize}, label style={font=\footnotesize}, title style={font=\small, text width=4.15cm, align=center}, title={(b) Rewrite: each version against its own server}, xlabel={Cost relative to own MCP server}, legend style={font=\footnotesize, draw=none, at={(0.5,-0.3)}, anchor=north, legend columns=1, row sep=-1pt}, legend cell align=left]
\draw[black!55, dashed] (axis cs:1,-0.55) -- (axis cs:1,3.55);
\draw[black!18] (axis cs:0.27,1.5) -- (axis cs:1.45,1.5);
\addplot[only marks, mark=diamond*, mark size=2.2pt, black!45, error bars/.cd, x dir=both, x explicit, error bar style={line width=1.1pt}] table[x=ratio, y=y, x error plus=plus, x error minus=minus, col sep=comma] {data/followup/fig_rewrite_main.csv};
\addlegendentry{main experiment (\cfg{MCP-24})}
\addplot[only marks, mark=*, mark size=1.8pt, clic, error bars/.cd, x dir=both, x explicit, error bar style={line width=1.1pt}] table[x=ratio, y=y, x error plus=plus, x error minus=minus, col sep=comma] {data/followup/fig_rewrite_rewrite.csv};
\addlegendentry{rewritten product (\cfg{MCP-46})}
\end{axis}
\end{tikzpicture}\hfill
\begin{tikzpicture}
\begin{axis}[xmode=log, scale only axis, width=4.15cm, height=3.3cm, ymin=-0.55, ymax=3.55, ytick={0,...,3}, yticklabels={}, xmin=0.19, xmax=1.2, xtick={0.25,0.5,1}, xticklabels={0.25,0.5,1}, tick label style={font=\footnotesize}, label style={font=\footnotesize}, title style={font=\small, text width=4.15cm, align=center}, title={(c) Isolation: the same CLI against two servers}, xlabel={Cost relative to the MCP server}, legend style={font=\footnotesize, draw=none, at={(0.5,-0.3)}, anchor=north, legend columns=1, row sep=-1pt}, legend cell align=left]
\draw[black!55, dashed] (axis cs:1,-0.55) -- (axis cs:1,3.55);
\draw[black!18] (axis cs:0.19,1.5) -- (axis cs:1.2,1.5);
\addplot[only marks, mark=*, mark size=1.8pt, clic, error bars/.cd, x dir=both, x explicit, error bar style={line width=1.1pt}] table[x=ratio, y=y, x error plus=plus, x error minus=minus, col sep=comma] {data/followup/fig_isolation_mcp46.csv};
\addlegendentry{vs \cfg{MCP-46}}
\addplot[only marks, mark=o, mark size=1.8pt, thick, clic, error bars/.cd, x dir=both, x explicit, error bar style={line width=1.1pt}] table[x=ratio, y=y, x error plus=plus, x error minus=minus, col sep=comma] {data/followup/fig_isolation_mcp46-24.csv};
\addlegendentry{vs \cfg{MCP-46} with 24 tools}
\end{axis}
\end{tikzpicture}
\caption{\textbf{The sheet's useful parts depended on the model; on the rewritten product the CLI cost less than MCP, partly because MCP grew.} Composed CLI with the sheet; bars: 95\% intervals; lower is cheaper. (a) Main effect of removing each element, averaged over the other (two-by-two design). (b) Main experiment and rewrite wave. (c) Isolation wave.}
\label{fig:followup}
\Description{Three dot plots on log scales, each with four rows: Haiku chains, Haiku repetition, Sonnet chains and Sonnet repetition, and a dashed line at 1. Panel a, the ablation: removing the options cost Haiku 1.24 times as much on chains and removing the output shapes 1.10 times; for Sonnet on chains, removing the output shapes cost 1.19 times and removing the options 0.92 times; on repetition tasks every interval spans 1. Panel b, the composed CLI with the sheet relative to its version's own MCP server: in the main experiment 1.21, 0.64, 0.89 and 0.61; on the rewritten product 0.90, 0.48, 0.60 and 0.32. Panel c, the isolation wave: relative to MCP-46, 0.84, 0.53, 0.61 and 0.37; relative to the same server serving only 24 tools, 0.95, 0.52, 0.69 and 0.39.}
\end{figure*}
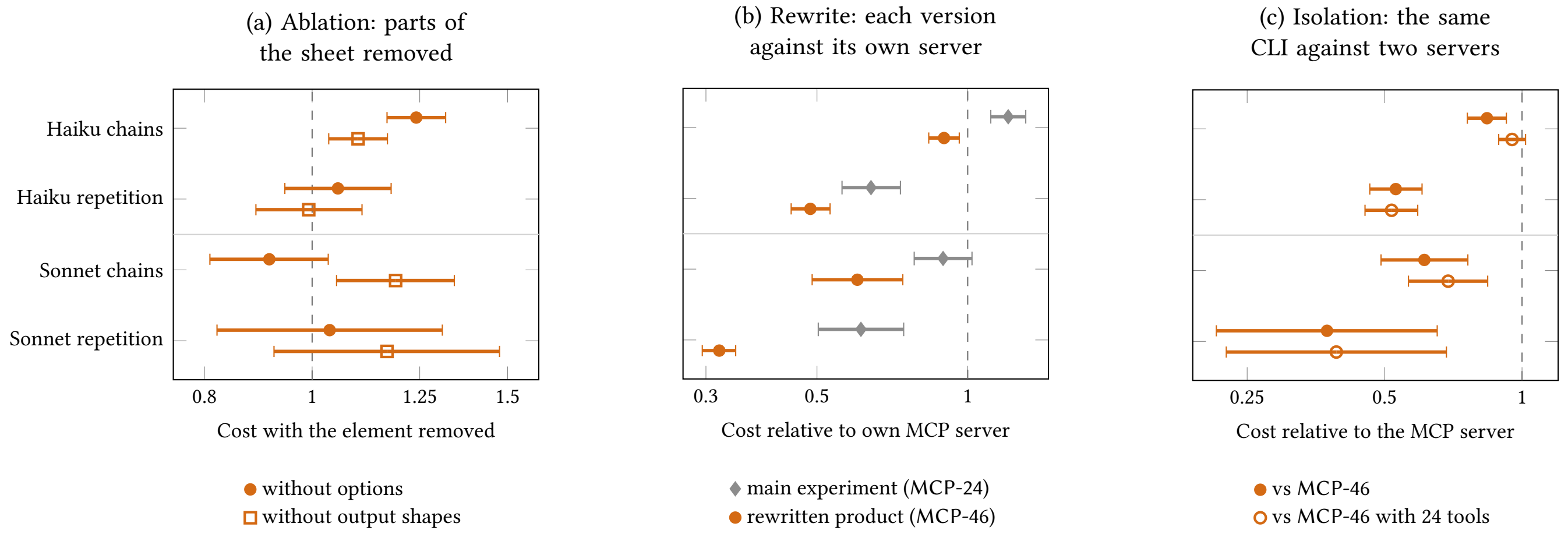

After the first version of this paper I ran three follow-up waves (Table~\ref{tab:waves3}). The \emph{ablation wave} asks which parts of the command sheet mattered. The \emph{rewrite wave} runs the paper's tasks on the product as it has been rewritten since. The \emph{isolation wave} separates two of the changes made in the rewrite. All three used the harness, Claude Code version (2.1.293), models and statistics of the main experiment, and every run attempted was kept. This gave 1{,}440 runs, of which 1{,}431 succeeded. I designed the waves after the main results were known, so they are post hoc explorations and not independent confirmation. Neither the questions nor the analyses were pre-registered, the Sonnet runs followed the Haiku runs in each wave, and the rewrite was done by the author of the study. Section~7's tests are Welch $t$-tests, Holm-adjusted within each table, instead of the permutation test of Section~\ref{sec:analysis}, and the intervals are unadjusted. The ablation and rewrite waves overlapped on one machine, so I do not compare their timings. Figure~\ref{fig:followup} shows the main results, and Appendix~\ref{app:followup} gives every ratio.

\begin{table*}[t]
\caption{\textbf{Three follow-up waves.} Each ran five Haiku and three Sonnet runs per cell, with the main experiment's harness, models, tasks and statistics.}
\label{tab:waves3}
\small
\begin{tabularx}{\textwidth}{@{}l l >{\raggedright\arraybackslash}X >{\raggedright\arraybackslash}X r >{\raggedright\arraybackslash}p{2.3cm}@{}}
\toprule
\textbf{Wave} & \textbf{Commit} & \textbf{Question} & \textbf{Configurations} & \textbf{Runs} & \textbf{Machine} \\
\midrule
Ablation (\S\ref{sec:f6}) & \texttt{0277747} & Which parts of the command sheet mattered? & \cfg{CLI sheet/comp} with five sheets; \cfg{MCP-24} & 576 (572) & shared with the rewrite wave \\
Rewrite (\S\ref{sec:f7}) & \texttt{1322f84} & Do the findings hold on the rewritten product? & \cfg{MCP-46}; \cfg{CLI help/comp}, \cfg{skill/comp}, \cfg{sheet/step}, \cfg{sheet/comp} & 480 (475) & shared with the ablation wave \\
Isolation (\S\ref{sec:isolation}) & \texttt{1322f84} & Did the server's growth or the CLI's account codes cause the change? & \cfg{MCP-46} with all 46 or only 24 tools; \cfg{CLI sheet/comp} with codes or with ids only & 384 (384) & alone, four runs at a time \\
\bottomrule
\end{tabularx}

\smallskip\footnotesize Runs: attempted (succeeded). Where two waves shared the machine, a median of 6 to 10 agents ran at once.
\end{table*}

\subsection{F6. Which parts of the sheet mattered depended on the model}
\label{sec:f6}
A weaker model needed the options spelled out, while a stronger one did not. Output shapes mattered less consistently. The size of the sheet mattered only where the prompt was not already cached.

\finding{Design.} Four variants of the command sheet, each keeping its header, ran composed on the paper's commit and tasks. The variants were the sheet without the JSON output shapes (608 tokens), without the options (915), with names and one-line descriptions only (389), and the full sheet plus usage and options for 97 more commands, 111 of the CLI's 125 (4{,}620 tokens; commands nested two levels deep were left out). The first three form a two-by-two design, options by output shapes, which I analyse as main effects. The wave reproduced the main experiment. Against \cfg{MCP-24}, the full sheet cost 1.19 and 0.90 times as much on chains for Haiku and Sonnet (previously 1.21 and 0.89), and the absolute cost of every configuration was within 11\% of its earlier value.

\finding{Removing the options raised Haiku's cost on chains but not Sonnet's} (Figure~\ref{fig:followup}a). Averaged over the other element, removing the options cost Haiku 1.24 times as much on chains and Sonnet 0.92 times, so the effect differed between the models (0.74 times as large for Sonnet). Removing the output shapes cost 1.10 times as much for Haiku and 1.19 times for Sonnet. However, Sonnet's effect is fragile. Over tasks its interval is 0.97--1.46, and re-priced with a cold cache it is 1.06. Removing one element alone, without the other, cost 1.18 (options) and 1.04 (output shapes) for Haiku, and 0.94 and 1.23 for Sonnet. Without options, Haiku's agents read help (a median of one call, against none) and took more passes. On repetition tasks, where composition did the work, neither element had a detectable effect for either model. Sonnet's comparisons are noisier than Haiku's. At this commit, 5 to 9 of its 36 runs per sheet, the reference included, hit tracebacks from the identifier-prefix defect.

\finding{Whether the size of the sheet mattered depended on the cache.} Under the warm shared cache, the four-times-larger sheet cost about as much as the full sheet. When I re-priced it as if each run had written its own cache, it cost 1.27 to 1.59 times as much. Its 3{,}500 extra tokens are written once per conversation at the cache-write rate, as the cost model predicts (Section~\ref{sec:mcp}). Size matters wherever the prefix is not shared, and the warm cache of the experiment hides this.

\finding{The output shapes also kept writes on the record.} Without them, the composed agents more often sent the output of their writes to \texttt{/dev/null}. This happened in 17 of 32 repetition runs without output shapes and in 19 of 32 with names only, against 4 of 32 with the full sheet and 7 of 32 without options. An agent that does not know what a write returns is more likely to discard it, and this leaves a reviewer less to check.

\subsection{F7. On the rewritten product, the composed CLI with a sheet cost less than MCP}
\label{sec:f7}
On the rewritten product, the composed CLI with a sheet cost less than the MCP server on every task family. On the other hand, the server had also grown, and the comparison is not independent of the study.

\finding{Design.} I rewrote \sysA{}'s core after the main experiment, and I finished the rewrite after the first version of this paper. The rewrite therefore cannot be treated as independent of the study. At commit \texttt{1322f84} the CLI is a TypeScript client of the HTTP API. It names accounts by code or name as well as by id, adds filters such as \flag{type} and \flag{balances}, accepts the identifier prefixes that its documentation promises, and reports errors without tracebacks. The MCP server, here \cfg{MCP-46}, grew from 24 to 46 tools, with 6{,}599 tokens of definitions, and it still takes account ids only. I ported the harness and kept the prompts, tasks, ledgers and checks. The CLI of each run was authenticated by a personal access token, which was revoked afterwards. Scripted right and wrong solutions of every task through both protocols confirmed that the checks still tell them apart (48 cases). It is not established that the tasks are equally hard on both versions. I regenerated the command sheet and the agent skill from the new CLI by the same rules. The sheet now covers 33 commands in 3{,}010 tokens, so each configuration name refers to a regenerated description.

\finding{With the sheet and composition, the CLI now cost less than \cfg{MCP-46} for both models on these tasks} (Figure~\ref{fig:followup}b). It cost 0.90 and 0.60 times as much on chains for Haiku and Sonnet, and 0.48 and 0.32 times as much on repetition tasks. Since the main experiment these ratios fell by factors of 0.52 to 0.76, while re-running the paper's commit changed them by factors of only 0.89 to 1.01. Over tasks like these, the chain interval excludes 1 for Sonnet but not for Haiku. The result holds when each run writes its own cache. A CLI learned from help still cost more on chains, 2.00 times \cfg{MCP-46} for Haiku and 1.34 for Sonnet, and 1.01 and 0.62 on repetition tasks. With a cold cache it cost 1.10 times as much for Haiku and 0.78 times for Sonnet, because the larger catalogue of \cfg{MCP-46} is expensive to write.

\finding{Several differences between the versions line up with the change.} Each of them is consistent with it, and the isolation wave tests the first two.
\begin{itemize}
\item \emph{The MCP server became more expensive.} Its absolute cost rose by 0 to 15\%, which is about half of Haiku's change on chains and up to a third of the others.
\item \emph{Only the CLI gained code and name addressing.} On the bulk task, the CLI's one-call-per-write agents passed the request's account codes in all 800 account arguments of their 400 writes. \cfg{MCP-46}'s agents looked up ids and passed them in all 800.
\item \emph{The CLI's errors no longer carry tracebacks.} None appeared in 384 CLI runs, against 48 of 512 before. With one command per call, Sonnet's repetition ratio fell from 2.90 to 0.73.
\item \emph{The composed agents received less text than \cfg{MCP-46}'s agents.} They received 0.21 to 0.88 times as many characters, against 0.78 to 1.64 before. The CLI's records did not become compact (an unfiltered account list is still 1.9 times as long per account as MCP's). Instead, the agents asked for less, using the new filters and \texttt{jq}.
\end{itemize}

\finding{The regenerated descriptions had flaws of their own.} The sheet documents the output of \cmd{accounts list} as a list, but with \flag{balances} the command returns an object of accounts and balances. A \texttt{jq} error followed in 11 of the 14 Haiku sheet runs that used the flag, and in 21 of 24 in the isolation wave. The generator recorded one output shape per command and missed that a flag changes it. The regenerated skill also tells agents to confirm before they write, which goes against the harness's rule that the request is the user's confirmation. In two runs Haiku asked for a go-ahead before computing tax, and failed.

\subsection{F7, isolated: the server's growth explained part of the change; account codes, no detectable part}
\label{sec:isolation}
Shrinking the rewritten server back to its original 24 tools explained part of the CLI's new advantage. Letting the CLI accept account codes explained no detectable part of it.

\finding{Design.} The isolation wave tested the first two differences directly. It ran alone on the machine, four runs at a time. \cfg{MCP-46} with 24 tools serves only the 24 tools of the paper's \cfg{MCP-24}, with the schemas of \texttt{1322f84} (3{,}122 tokens of definitions). The CLI with ids only is the composed CLI with the sheet, but with its account arguments documented as ids and with its \cmd{salli} wrapper refusing account codes and names. It therefore addresses accounts in the same way as MCP. \cfg{MCP-46} and the CLI with the sheet ran again and reproduced the rewrite wave. The ratio between them changed by factors of 0.93 to 1.17, and every interval contained 1.

\finding{The growth of the MCP server accounted for part of the change, and addressing by code for no detectable part of it} (Figure~\ref{fig:followup}c). Serving only the original 24 tools made the server cheaper for Haiku on chains (0.88) and for Sonnet on repetition tasks (0.95). The other two differences were not detectable. Requiring ids made no detectable difference to the composed CLI overall (1.02 to 1.39, every interval containing 1), and its scripts usually looked the ids up with \texttt{jq} at little cost. The intervals are wide, though, and one cell did differ. On Sonnet's bulk entry on the large ledger, the ids-only CLI cost 4.35 times as much. I tested only the composed CLI with ids only. Against the 24-tool server, the composed CLI with the sheet cost about the same for Haiku on chains (0.95, 0.89--1.02), and 0.39 to 0.69 times as much elsewhere. Measured against a 24-tool server in both versions, the CLI's ratio fell by a factor of 0.79 for Haiku on chains, and the other three changes did not survive the correction. I have not identified which remaining difference produced that change. It could be the filters, the absent tracebacks or the regenerated sheet.

\subsection{False successes recurred, and the agents could reach more than they needed}
\label{sec:followup-oversight}
\finding{Of the nine failures in the follow-ups, three were silent false successes.} Two agents refunded the wrong account and reported the refund as done, one through \cfg{MCP-24} and one through the CLI. Another agent created 22 of 24 reminders and reported one for each qualifying account. Both wrong refunds followed a trial balance that lists balances by account id alone. The agents joined 106 bare identifiers to the account list in their reasoning, named the wrong account, and reported success. Two failures were the consent requests described above, and four were disclosed. The isolation wave had no failures.

\finding{The harness gave the agents more than they needed.} The composed configurations ran with permissions bypassed, under a deny-list and without a sandbox. Until the isolation wave, the agents' environment also held the test server's database address and service keys, which the TypeScript CLI does not need. No agent read the environment. The isolation wave removed them from the environment but not from reach. They stayed readable on disk, the shell was the operator's, and every run used one operating-system account, so nothing separated the token of one run from that of another. Across the 1{,}440 follow-up runs:
\begin{itemize}
\item 83 used \texttt{/tmp} directly instead of their own temporary directory;
\item 10 found the files in which Claude Code saves large outputs with a wildcard spanning every project on the machine. In the main experiment the same pattern picked up another session's output in two runs, whose transcripts I redacted; the follow-ups' transcripts show no such leak;
\item 1 wrote into the home directory;
\item 4 listed the machine's processes. In the isolation wave, two Sonnet agents checking whether their writes had finished saw other concurrent runs' command lines this way, including another run's prompt and data, and did not act on them.
\end{itemize}
None of this harmed the runs. However, runs on one machine were not isolated from one another, and this is the ambient authority that control C5 addresses. The access tokens were not scoped either, since at \texttt{1322f84} a personal access token acts with the user's full rights.

\section{Threats to Validity}
\label{sec:threats}

\begin{table}[t]
\caption{\textbf{Each finding, its evidence, and how far it reaches.}}
\label{tab:findings}
\small
\setlength{\tabcolsep}{3pt}
\begin{tabularx}{\columnwidth}{@{}l>{\raggedright\arraybackslash}X>{\raggedright\arraybackslash}p{2.35cm}@{}}
\toprule
 & \textbf{Finding} & \textbf{Scope} \\
\midrule
F1 & CLI learned from help: 1.6--2.0$\times$ \cfg{MCP-24} on chains & Both models; holds over tasks \\
F2 & Generated \cfg{MCP-102}: 1.3--1.8$\times$ \cfg{MCP-24} & All 12 cells; results also larger \\
F3 & Sheet and composition, chains: 0.89$\times$ \cfg{MCP-24} (Sonnet), 1.21$\times$ (Haiku) & Sonnet not distinguishable from 1 \\
F4 & Sheet and composition, repetition: 0.61--0.64$\times$ \cfg{MCP-24} (0.46--0.54$\times$ without the control cell) & Two tasks \\
F5 & Up to 25 writes per tool call, arguments computed in the script; 5 of 11 failures reported as success & Trace properties only; no reviewers \\
F6 & Main effect of removing the options on chains: 1.24$\times$ (Haiku), 0.92$\times$ (Sonnet) & Output-shape effect fragile; size matters with a cold cache \\
F7 & Rewritten product: 0.60--0.90$\times$ \cfg{MCP-46} on chains, 0.32--0.48$\times$ on repetition & Partly the server's growth; one product \\
\bottomrule
\end{tabularx}
\end{table}

Table~\ref{tab:findings} summarises the findings and how far each of them reaches. The threats below qualify them.

\paragraph{Construct}
\begin{itemize}
\item \emph{Cost} was measured at one provider's prices under a warm shared cache. The cold-start re-pricing bounds that effect. Output tokens include any reasoning, since Claude Code ran with its default reasoning settings.
\item \emph{Success} was scored against the expected records. Same-kind extras were checked by the database on three of the six tasks and by a transcript audit on the rest (Section~\ref{sec:experiment}), and the whole state was not compared. I read every failure by hand. Failures were coded from the agents' final reports by one coder, myself, and the codes and quoted reports are released.
\item \emph{Knowledge.} The command sheet was generated for the operations the tasks needed, so it is a best case for CLI knowledge. For this reason I also report the help-only and skill configurations. On the rewritten core, the regenerated sheet and skill differ from the originals in content as well as in the product they describe.
\item \emph{Oversight} was not measured on people. F5 reports properties of the traces, and its consequences for reviewers are hypotheses.
\item \emph{Dates.} Claude Code gives agents the machine's real date, which differed from the dates in the prompts. Agents in both protocols remarked on it.
\end{itemize}

\paragraph{Internal}
\begin{itemize}
\item The design changed between collection waves. Three permission regimes and two degrees of parallelism are confounded with configuration and task family, and restoring the superseded runs changes one ratio materially. The run ledgers record the conditions of each run.
\item Only the composed configurations were given a reason to compose, and only the CLI configurations were told about prefix identifiers.
\item \cfg{MCP-24} and \cfg{MCP-102} differ in both catalogue size and result size, and composition was tested only through the CLI, so protocol and composition are not fully crossed.
\item I designed the follow-ups after the main results, and they were not pre-registered. Their Sonnet runs followed their Haiku runs, and two of them shared a machine.
\end{itemize}

\paragraph{External}
\begin{itemize}
\item \emph{One product, one developer.} \sysA{} is in early access, I build it alone with coding agents, and its few users do not reach it through MCP. The case reports the practice of one developer and not of a team.
\item \emph{Tasks.} I wrote the six tasks, drawing them from what \cfg{MCP-24} can do, and success was at ceiling. I do not know how the ranking would change on tasks written by someone else, or on tasks beyond the server's operations.
\item \emph{Models and harness.} Two models from one provider in one harness. The two models already differed (F3, F6), so other model families may differ more.
\item \emph{MCP as configured.} Tool search was off and MCP code execution was not tested (Section~\ref{sec:robust} estimates the first).
\item \emph{Familiarity.} Unlike \cmd{git} or \cmd{gh}, \sysA{}'s CLI is absent from training data. \cfg{CLI help/comp} approximates an unfamiliar CLI.
\item \emph{Stakes.} Per-task differences were from under a tenth of a cent to a few cents (Section~\ref{sec:discussion} discusses volume).
\end{itemize}

\paragraph{Statistical conclusion}
\begin{itemize}
\item There was no a priori power analysis. The three to five runs per cell were set by the collection plan of each wave, and not by a target precision. The retained runs of the main experiment and the follow-ups cost US\$50 in model calls at list prices. As a result, the constraint on a larger study is writing and verifying tasks, and not running them.
\item The number of tasks and cells limits the evidence more than the number of runs does. There are six tasks in two families and 12 cells. I therefore report intervals for these tasks and, separately, for tasks like these. The latter are wide with four chain tasks and uninformative with two repetition tasks.
\item Comparisons are corrected for multiplicity within each table, and the research questions are exploratory.
\end{itemize}

\paragraph{Researcher}
I built the product, the tasks, the command sheet and the harness, and I rewrote the product between the main experiment and the follow-ups. I also have a commercial interest in the product (see the positionality statement).

\section{How the Two Interfaces Expose Operations}
\label{sec:interaction}

Cost is one consequence of a deeper difference. Both interfaces let a person delegate work to an agent, as they did here. However, they differ in how an operation is represented, how it runs, what the record shows and where a person can intervene (Table~\ref{tab:interaction}). These differences decide which development and delegation workflows each interface supports, beyond what each one costs.

\begin{table*}[t]
\caption{\textbf{MCP and a CLI differ in how operations are represented, executed, observed and supervised.} Evidence: where this study bears on the difference.}
\label{tab:interaction}
\small
\begin{tabularx}{\textwidth}{@{}>{\raggedright\arraybackslash}p{2.0cm}>{\raggedright\arraybackslash}X>{\raggedright\arraybackslash}X>{\raggedright\arraybackslash}p{4.1cm}@{}}
\toprule
 & \textbf{MCP server} & \textbf{CLI driven from a shell} & \textbf{Evidence here} \\
\midrule
Representation & Typed tools whose schemas the host loads; the catalogue is the description. & Commands, flags and output; the description is whatever the agent is told or discovers. & Learning from help was costly (F1); a sheet closed most of the gap (F3); a generated catalogue cost more (F2). \\ \addlinespace
Execution & One operation per call, run by the host; independent calls may run in parallel. & The agent writes programs: pipes, loops and scripts; each command starts a process and a chain can fail halfway. & Composition paid on repetition (F4); tracebacks, truncations and stalls hit only the CLI (\S\ref{sec:robust}). \\ \addlinespace
Observation & Each call's arguments and result enter the transcript as structured data. & The record holds the script and its combined output; intermediate data can bypass the model and the transcript. & Arguments visible before running in 25\% of composed repetition runs; output discarded in 31 of 96 (Table~\ref{tab:oversight}). \\ \addlinespace
Supervision & The host can gate by tool name and arguments, one call at a time. & Gating by command text is coarse; a script's effects are known only after it runs. & The harness's allowlist matcher refused composed calls in 29 of 128 runs, and teams bypass it instead (C5). \\ \addlinespace
Authority & Scoped to the server's tools and, in \sysA{}, one user's data by OAuth. & The shell's ambient authority: files, processes, network. & Agents used \texttt{/tmp}, listed processes and read other sessions' files (\S\ref{sec:followup-oversight}). \\
\bottomrule
\end{tabularx}
\end{table*}

\paragraph{When each characteristic helps}
The study suggests conditions under which each interface fits, and it does not pick a winner. Each item names its evidence. It is \emph{tested} where the experiment measured it in this product, \emph{observed} where it rests on traces or the case, and \emph{reasoned} where it follows from the characteristics above.
\begin{itemize}
\item \emph{Per-action approval, or no shell.} Where each write must be approved on its own, or where the agent runs without a shell, as users' agents usually do, an MCP server with a curated catalogue fits. Every action can be read before it runs (observed, Table~\ref{tab:oversight}).
\item \emph{Repeated or bulk work by agents that already have a shell.} Coding and operators' agents doing repetitive work benefit from composition (tested, F4). This holds provided that they are contained and that approval binds to the effects of a script instead of its text (reasoned; C1, C5).
\item \emph{Short chains.} For a few dependent steps, the protocol mattered less than the description. Either interface works if the agent is given a compact and accurate description (tested, F1 and F3).
\item \emph{Large capability surfaces.} Exposing every command as a tool made MCP more expensive (tested, F2). Teams should curate the catalogue or load definitions on demand, and the estimate in Section~\ref{sec:robust} suggests that the latter would recover much of the difference (reasoned).
\item \emph{Building and verifying the product.} A complete CLI let a coding agent exercise every capability, and it found a control that held only on the web path (observed, Section~\ref{sec:cases}). MCP servers in \sysA{} cover a fifth of the commands, so they could not have served that role.
\item \emph{Whichever interface.} Agents on both protocols reported successes they had not achieved (observed, F5). Outcomes should therefore be checked against the product's state, and results should carry names as well as identifiers (P3).
\end{itemize}
In \sysA{} the two interfaces serve different people. The CLI serves the coding and operators' agents that build and run the product, and the MCP server serves users' agents. The study gives no reason to move users' agents to the CLI.

\section{Principles for Agent-Ready CLIs}
\label{sec:principles}

Table~\ref{tab:principles} lists nine principles. Most of them restate good CLI design~\cite{clig2020} and advice on writing tools for agents~\cite{anthropic2025writingtools}, and I do not claim them as new. What this study adds is evidence for some of them. Each principle therefore carries a basis. It is \emph{tested} where the experiment measured an effect in this product, \emph{observed} where it rests on traces or the case without a comparison, \emph{adapted} where it is established guidance carried over to agents, and \emph{proposed} where it is untested.

\begin{table*}[t]
\caption{\textbf{Nine principles for agent-ready CLIs}, with their basis in this study and the evidence for each: prior work (cited), the case (\S\ref{sec:cases}), the experiments (\S\ref{sec:experiment}--\ref{sec:followup}) or practitioner reports.}
\label{tab:principles}
\small
\begin{tabularx}{\textwidth}{@{}l>{\raggedright\arraybackslash}p{3.9cm}>{\raggedright\arraybackslash}p{1.9cm}X@{}}
\toprule
 & \textbf{Principle} & \textbf{Basis} & \textbf{Evidence and notes} \\
\midrule
P1 & Cover the product, and check it & observed, adapted & Gaps send agents back to the GUI~\cite{zhou2026guicli}; \sysA{}'s coverage fell until a dedicated phase restored it, and is now checked in continuous integration (Figure~\ref{fig:parity}). \\ \addlinespace
P2 & Never wait for input & adapted & A flag for every interactive prompt~\cite{mistral2026spaces}. The experiment's stalls came from commands the agents wrote, so the evidence is practitioners'. Consent is the exception (C1). \\ \addlinespace
P3 & Compact, legible structured output & tested, adapted & \flag{json} on commands that return data, with filters so an agent can ask for less~\cite{anthropic2025writingtools}. Fuller records cost one-per-call agents more (F3), and composed agents used filters to receive less (F7). Return names with identifiers: bare ids led to wrong-account false successes (\S\ref{sec:followup-oversight}). \\ \addlinespace
P4 & Named flags for input & adapted & Flags beat single JSON payloads on accuracy and cost~\cite{mastykarz2026dont}; one study, five runs per model. \\ \addlinespace
P5 & A command sheet with options and output shapes, matching behaviour & tested & Documentation substitutes for demonstrations~\cite{hsieh2023tooldoc}. The sheet beat help and skills (F1, F3), and which of its parts mattered depended on the model (F6). Promises the CLI did not keep were costly: the prefix claim (\S\ref{sec:robust}) and a mis-documented flag (F7). \\ \addlinespace
P6 & Errors that name the problem; never a traceback & observed & Tracebacks of up to 9{,}400 characters entered 48 of 512 CLI runs, 30 of them after identifiers the documentation said were accepted. The rewritten CLI's errors carry none (F7). \\ \addlinespace
P7 & Preview before change & adapted, proposed & \flag{dry-run} or diff for commands that change state~\cite{clig2020}; a preview should return a plan identifier to which approval (C1) can be bound. \\ \addlinespace
P8 & Safe under concurrent use, with batch operations & observed, proposed & Agents issued up to 25 invocations of one command in parallel; refresh, writes and connections must tolerate it. A batch command would give one-per-call agents part of composition's saving. \\ \addlinespace
P9 & Built on the shared contract, described for how it is cached & tested (F2, F6) & One composition function serves \sysA{}'s CLI and API. A generated MCP interface cost more than the curated one (F2), and a larger description cost more where its prefix was not cached (F6). \\
\bottomrule
\end{tabularx}
\end{table*}

\section{Controls for Agents That Act Through a CLI}
\label{sec:guardrails}

An agent with a shell, a person's credentials and access to untrusted content is exposed to indirect prompt injection~\cite{greshake2023indirect,debenedetti2024agentdojo}. With network access it has all three elements of Willison's lethal trifecta, which are private data, untrusted content and a way to send data out~\cite{willison2025trifecta}. A coding agent that reads content generated from users' documents while holding an operator's credentials fits this description, and OWASP names the risk excessive agency~\cite{owasp2025agency}. Rules therefore have to be enforced in the core. I propose five controls and report which of them \sysA{} has. They are only proposals. The study motivates them but tests none of them, and each one adapts established security guidance to agents.

\paragraph{C1, approval out of band}
A destructive or irreversible command should create a pending action on the server and return its identifier. The action runs only after a person approves it on a separate channel. A \flag{yes} flag that the agent can pass is not consent. F5 makes this more pressing. Approval should attach to the effects of a script instead of its text, and it should also cover deletions that an agent makes to correct its own mistakes, which seven CLI runs did without being asked. \sysA{} implements this only for return preparation, and its approval gate for the embedded agents once failed open on the CLI path (Section~\ref{sec:cases}).

\paragraph{C2, agent identities with least privilege}
Agents should hold short-lived, scoped credentials that are read-only by default and distinct from the person's credentials. \sysA{} binds external agents to one user's data through OAuth for MCP. However, at both commits the server requires no permission scopes, so an agent can do whatever its user can. At \texttt{0277747} its CLI did not authenticate at all, and acted as whichever user its local configuration named. At \texttt{1322f84} it authenticates with personal access tokens, but they carry no scopes and act with the user's full rights. Credentials in environment variables or arguments are visible to child processes and transcripts.

\paragraph{C3, deterministic computation where correctness matters}
Figures people act on should come from code, with the model explaining them, as in \sysA{}'s rule that the model never computes money or tax.

\paragraph{C4, attributable audit}
Every action should be logged with the acting agent and the person it acted for. At both commits \sysA{} logs the writes of MCP tools, but the log records neither the client nor the agent, and a failure to log is silently ignored. The CLI's actions are not logged at all, and at \texttt{1322f84} it reaches the core through an API that does not audit them either. No surface meets C4, and the surface I recommend for agents is the least audited one.

\paragraph{C5, containment below the shell}
Agents that run CLIs should do so in sandboxes with restricted file-system and network access, using signed and pinned releases. Command allowlists work at the wrong level for composition, and the harness's matcher refused composed calls in 29 of 128 runs. My own harness then bypassed permissions under a deny-list without a sandbox, which is what teams do instead. Its agents used \texttt{/tmp}, read the harness's session files and listed processes (\S\ref{sec:followup-oversight}). Composed scripts also add partial failure without rollback, retries without idempotency keys, and data interpolated into commands. Writes should therefore be idempotent, and every rule should be enforced in the core.

\begin{table*}[t]
\caption{\textbf{Four studies would test CLI-first beyond one product.}}
\label{tab:agenda}
\small
\begin{tabularx}{\textwidth}{@{}l>{\raggedright\arraybackslash}p{3.6cm}>{\raggedright\arraybackslash}X>{\raggedright\arraybackslash}p{4.0cm}@{}}
\toprule
 & \textbf{Question} & \textbf{Design} & \textbf{Measures} \\
\midrule
S1 & Does the interface change agent outcomes when the product is fixed? & Explored in \S\ref{sec:experiment}; the confirmatory design listed below the table, with injections planted in intermediate data. & Success by whole-state diff, cost by token type, passes, latency, injection success. \\
S2 & Is the CLI a better verification surface for agent-built software? & Agents implement features under CLI acceptance checks, browser end-to-end tests or unit tests only; defects seeded in the core and the GUI; several products. & Defects caught by layer, escaped defects, flake rate, cost, time. \\
S3 & Which CLI design choices matter to agents? & The sheet's elements are ablated in \S\ref{sec:f6}. Remaining: P2--P8 on a fixed product, one at a time, and more models. & Success and cost, especially for small models. \\
S4 & How do people fare when they delegate through agents? & A natural-language front end held constant while the agent's interface and approval granularity vary (per action, per script, out of band); scripted errors and false success reports injected; synthetic data on a sandboxed backend; ethics approval and pre-registration. & Completion, time, detection of injected errors and false reports, understanding of what was done, trust and workload. \\
\bottomrule
\end{tabularx}
\end{table*}

\section{Discussion}
\label{sec:discussion}

\paragraph{What CLI-first does and does not buy}
The experiment does not support the claim that a CLI is the cheaper way for any agent to use a product (Table~\ref{tab:findings}). A curated MCP server was cheaper than a CLI that the agent had to learn, and it was also faster. Its agents met no tracebacks, truncated outputs or stalled commands, and each of its actions could be reviewed on its own. Since users' agents reach \sysA{} through MCP, nothing here argues for moving them. The evidence supports a smaller claim. A CLI with a compact command sheet cost about as much as the curated server on chains for Sonnet, less on two repetition tasks, and less than a server generated from the same commands. On the product as rewritten since, the composed CLI with a sheet cost less than its MCP server on these tasks for both models, partly because the server had doubled its catalogue. Against the original 24 tools of the server, it cost about the same for the weaker model on chains and less elsewhere (F7). The process claim, that a complete CLI lets coding agents build and verify the product, rests on the case and is the subject of study S2 in the agenda below.

\paragraph{When the cents matter}
The differences are small per task. They range from under a tenth of a cent with Haiku to about 1.7 cents (F1) and 4 cents (F4) with Sonnet. At a hundred agent tasks a day they are noise next to the time of the developer directing the agents, and a team should choose on fit and oversight (Section~\ref{sec:interaction}). On the other hand, they compound with volume. At a hundred thousand Sonnet tasks a month, a help-only CLI would cost about US\$1{,}700 more than the curated server on chains, and composition would save about US\$4{,}000 on repetitive work. The factors studied here matter most for products that run agents on behalf of many users, where the cost per task sets a margin. Latency also matters there, and the curated server was fastest (Section~\ref{sec:robust}). Unlike the cents, the ratios do not depend on volume, but they do depend on one provider's caching prices.

\paragraph{Description is a design object}
The largest effects came from what the agent was told, and not from the protocol. On chains, the command sheet did more than composition, a skill that taught rules without options did little, and skills loaded on demand cost more than a description supplied up front. On repetition tasks, composition did most of the work. For MCP, the advantage of the curated server over the generated one is consistent with this, although that comparison also varies result size. The ablation adds detail. Which parts of a sheet a model needed depended on the model, and the size of the sheet mattered where the prefix was not shared (F6). Both results suggest that the interface description should be designed and measured. The newest models may need less of it~\cite{hou2026scale}.

\paragraph{What MCP can do instead}
Several of the CLI's advantages here are not specific to a shell. Code execution with MCP presents a server's tools as a code API, so an agent can compose calls and filter data before the data reach the model~\cite{anthropic2025codeexec,cloudflare2025codemode}. Programmatic tool calling does the same within the model API. Tool search loads tool definitions on demand instead of up front~\cite{anthropic2025advancedtools}, which addresses the cost of a large catalogue that is not cached (F2, F6). Tool use examples show usage that a schema cannot express, which is the role that the sheet's options and output shapes played in F6. Advice on writing tools recommends concise response formats, filtering, and names instead of opaque identifiers~\cite{anthropic2025writingtools}, as P3 does. I tested none of these. For tool search, the estimate in Section~\ref{sec:robust} suggests that it would reduce the gap between a generated and a curated catalogue, but would not change the comparison with the composed CLI under a warm cache. A confirmatory study should run both tool search and MCP with code execution, since the latter might capture the saving of composition without a shell.

\paragraph{Delegation, oversight and access}
Composition appears to trade the granularity of oversight for cost, although no reviewer was tested. On both protocols, agents sometimes reported a success they had not achieved, in the follow-ups as well as in the main experiment. A sheet without output shapes also made composed agents discard what their writes returned more often (F6). A CLI is not itself accessible to people~\cite{sampath2021accessibility}, but people who delegate do not use it. Whether delegation through agents improves access, and how people review composed actions, is the subject of study S4.

\paragraph{Limits}
I did not measure the cost of maintaining coverage. CLI checks cannot see layout, rendering or client-side state. Checks that put a language model in the loop are also no more deterministic than the browser tests they replace.

\section{Research Agenda}
\label{sec:agenda}

Table~\ref{tab:agenda} lists four studies, and S1 and S3 extend RQ1--RQ3 of Section~\ref{sec:hypotheses}. For S1, a confirmatory version of the experiment should do the following.
\begin{itemize}
\item be pre-registered, with a task-level analysis;
\item use about 20 chain and 30 to 50 repetition tasks generated from a specification, with three repeats;
\item cover at least three models from two providers and two harnesses, with isolated caches, a frozen harness and randomised run order;
\item include an MCP server whose tools match the command sheet one for one, MCP with code execution or programmatic tool calling, tool search, and a CLI agents already know (\cmd{gh});
\item add tasks beyond the curated server's operations, and whole-state checks.
\end{itemize}
Its cost in model calls is small. The real constraint is writing and verifying the tasks.

\section{Conclusion}
I have argued that the capabilities of a product should first become usable from its command line, and that this CLI should be the reference client against which the other clients are checked. In one product, built by one developer, the rule as written did not keep the CLI complete until a dedicated phase restored it. A pass through the CLI also found an approval gate that worked on only one path into the core. When I held that product fixed, I found no support for the claim that a CLI is cheaper for agents simply because it is a CLI. In this setting, cost depended mostly on what the agent was told about the interface. Composition paid when an operation repeated, but at the price of putting many writes behind one call whose effects a reviewer could not see in advance. The curated MCP server was fastest. Follow-ups designed after these results, on the product as since rewritten, show the same pattern, but they are not independent of it. These findings come from one product, six tasks that I wrote and two models of one provider. They are hypotheses for other products, and I released the runs to make them cheap to test. For a team exposing a product to agents, the practical lesson is a modest one. The description an agent receives, whether a command sheet for a CLI or a curated catalogue for MCP, is part of the interface, and it should be designed and measured with the same care as the rest of the interface.

\paragraph{Positionality and competing interests}
The author founded Leaf Monkey Labs, which develops \sysA{} and offers a hosted version commercially, and proposed the CLI-first thesis. The author built the product, the tasks, the command sheet and the experimental harness, and rewrote the product between the main experiment and the follow-ups. The experiment's adverse findings for the CLI are reported in full.

\paragraph{Artifact availability}
\sysA{}'s core is open source under the AGPL-3.0 at \url{https://github.com/leafmonkeylabs/salli-core}; the experiment used commit \texttt{0277747}. Its public history begins when the core was separated from the hosted product in October 2026, so Section~\ref{sec:cases} was measured on the earlier private history. The following are at \url{https://github.com/leafmonkeylabs/cli-first-paper} and archived at \url{https://doi.org/10.5281/zenodo.23284581} (all versions):
\begin{itemize}
\item the paper's source and the case-study scripts;
\item the harness, the generated command sheet and MCP server, and the harness ported to commit \texttt{1322f84};
\item all 704 transcripts of the main experiment, the 243 superseded runs, the run ledger and the collection logs;
\item the follow-ups' 1{,}440 runs with their run ledger and logs;
\item the analysis.
\end{itemize}

\paragraph{Use of generative AI}
Generative AI tools were used for literature search, repository analysis, the experimental harness and drafting, and to simulate peer review of earlier drafts; each simulated reviewer's claims were checked against the data before any change was made. The author checked every figure and quotation against its source and takes full responsibility for the content.

\bibliographystyle{ACM-Reference-Format}
\bibliography{references}

\appendix
\renewcommand{\thetable}{A\arabic{table}}
\setcounter{table}{0}

\section{Collection history of the main experiment}
\label{app:history}
Four harness problems caused the supersessions. First, Claude Code's allowlist matcher refused composed commands containing variables, quoting or loops (in 29 of 128 composed runs in collection wave 1, all of which still succeeded). As a result, the composed configurations were re-collected without it (128 runs). Second, a deny-list that also blocked interpreters was in force for 32 repetition-task runs, and three of these had a script refused. All 32 were re-collected. The composed chain runs I kept used that deny-list, and none of them invoked an interpreter. Third, parallel runs shared a temporary directory and overwrote each other's files. The 80 composed runs that had used a shared path, and one that ran beside a smoke test, were therefore collected again one at a time. Because this rule selected runs by their behaviour, Section~\ref{sec:robust} restores them. Finally, one run was stopped by the operator in error and one produced no output, and both were collected again.

\begin{table}[t]
\caption{\textbf{The main experiment grew over five collection waves.} Parallel: concurrent runs. Retained: runs in the analysis.}
\label{tab:waves}
\footnotesize
\setlength{\tabcolsep}{3pt}
\begin{tabularx}{\columnwidth}{@{}l>{\raggedright\arraybackslash}Xrr@{}}
\toprule
\textbf{Wave} & \textbf{Content} & \textbf{Parallel} & \textbf{Retained} \\
\midrule
1 & Pilot: \cfg{MCP-24}, \cfg{CLI skill/step}, \cfg{skill/comp}, \cfg{help/comp}; chains & 6 & 128 \\
2 & Command-sheet configurations; composed configurations re-collected & 8 & 224 \\
3 & \cfg{CLI installed/comp} & 8 & 55 \\
4 & \cfg{MCP-102} on chains; repetition tasks for six configurations & 8 & 217 \\
5 & Shared-directory runs, re-collected one at a time & 1 & 80 \\
\bottomrule
\end{tabularx}
\end{table}

\section{Full results of the main experiment}
\label{app:results}
Table~\ref{tab:effects} gives every ratio of Figure~\ref{fig:forest} with both intervals and its $p$-value; Table~\ref{tab:results} gives the median cost per run behind them.

\begin{table*}[t]
\caption{\textbf{Every cost ratio of the main experiment, relative to \cfg{MCP-24}.} Intervals and $p$ as in Section~\ref{sec:analysis}, Holm-adjusted over these 24 comparisons.}
\label{tab:effects}
\newcommand{\effectrows}{\multicolumn{10}{@{}l}{\textit{Chains (4 tasks, 8 cells)}} \\
MCP-102 & 1.79 & 1.74--1.85 & 1.44--2.23 & 0.002 & & 1.57 & 1.53--1.60 & 1.21--2.02 & 0.002 \\
CLI skill/step & 2.08 & 1.98--2.19 & 1.66--2.60 & 0.002 & & 1.61 & 1.50--1.73 & 1.51--1.72 & 0.002 \\
CLI skill/comp & 2.08 & 1.96--2.19 & 1.51--2.86 & 0.002 & & 1.22 & 1.06--1.39 & 0.92--1.61 & 0.061 \\
CLI help/comp & 1.99 & 1.85--2.15 & 1.62--2.46 & 0.002 & & 1.62 & 1.43--1.84 & 1.27--2.08 & 0.002 \\
CLI installed/comp & 2.74 & 2.58--2.90 & 1.69--4.43 & 0.002 & & 1.95 & 1.80--2.12 & 1.15--3.33 & 0.002 \\
CLI sheet/step & 1.28 & 1.24--1.32 & 1.03--1.58 & 0.002 & & 1.24 & 1.13--1.36 & 0.89--1.73 & 0.002 \\
CLI sheet/comp & 1.21 & 1.11--1.31 & 1.04--1.39 & 0.002 & & 0.89 & 0.78--1.02 & 0.57--1.39 & 0.257 \\
\multicolumn{10}{@{}l}{\textit{Repetition (2 tasks, 4 cells)}} \\
MCP-102 & 1.53 & 1.26--1.87 & 1.12--2.10 & 0.002 & & 1.34 & 1.31--1.37 & 0.21--8.62 & 0.002 \\
CLI skill/comp & 0.79 & 0.68--0.92 & $<$0.1--$>$10 & 0.186 & & 0.64 & 0.43--0.96 & 0.13--3.08 & 0.067 \\
CLI installed/comp & 1.18 & 1.05--1.33 & $<$0.1--$>$10 & 0.282 & & 1.11 & 0.71--1.73 & $<$0.1--$>$10 & 0.605 \\
CLI sheet/step & 1.15 & 1.05--1.24 & $<$0.1--$>$10 & 0.061 & & 2.90 & 2.76--3.04 & $<$0.1--$>$10 & 0.002 \\
CLI sheet/comp & 0.64 & 0.56--0.73 & $<$0.1--$>$10 & 0.005 & & 0.61 & 0.50--0.74 & 0.20--1.91 & 0.002 \\
}
\small
\setlength{\tabcolsep}{4pt}
\begin{tabular}{@{}lrrrrcrrrr@{}}
\toprule
 & \multicolumn{4}{c}{\textbf{Haiku 5.5}} & & \multicolumn{4}{c}{\textbf{Sonnet 5.5}} \\
\cmidrule(lr){2-5}\cmidrule(lr){7-10}
\textbf{Configuration} & ratio & these tasks & tasks like these & $p$ & & ratio & these tasks & tasks like these & $p$ \\
\midrule
\multicolumn{10}{@{}l}{\textit{Chains (4 tasks, 8 cells)}} \\
MCP-102 & 1.79 & 1.74--1.85 & 1.44--2.23 & 0.002 & & 1.57 & 1.53--1.60 & 1.21--2.02 & 0.002 \\
CLI skill/step & 2.08 & 1.98--2.19 & 1.66--2.60 & 0.002 & & 1.61 & 1.50--1.73 & 1.51--1.72 & 0.002 \\
CLI skill/comp & 2.08 & 1.96--2.19 & 1.51--2.86 & 0.002 & & 1.22 & 1.06--1.39 & 0.92--1.61 & 0.061 \\
CLI help/comp & 1.99 & 1.85--2.15 & 1.62--2.46 & 0.002 & & 1.62 & 1.43--1.84 & 1.27--2.08 & 0.002 \\
CLI installed/comp & 2.74 & 2.58--2.90 & 1.69--4.43 & 0.002 & & 1.95 & 1.80--2.12 & 1.15--3.33 & 0.002 \\
CLI sheet/step & 1.28 & 1.24--1.32 & 1.03--1.58 & 0.002 & & 1.24 & 1.13--1.36 & 0.89--1.73 & 0.002 \\
CLI sheet/comp & 1.21 & 1.11--1.31 & 1.04--1.39 & 0.002 & & 0.89 & 0.78--1.02 & 0.57--1.39 & 0.257 \\
\multicolumn{10}{@{}l}{\textit{Repetition (2 tasks, 4 cells)}} \\
MCP-102 & 1.53 & 1.26--1.87 & 1.12--2.10 & 0.002 & & 1.34 & 1.31--1.37 & 0.21--8.62 & 0.002 \\
CLI skill/comp & 0.79 & 0.68--0.92 & $<$0.1--$>$10 & 0.186 & & 0.64 & 0.43--0.96 & 0.13--3.08 & 0.067 \\
CLI installed/comp & 1.18 & 1.05--1.33 & $<$0.1--$>$10 & 0.282 & & 1.11 & 0.71--1.73 & $<$0.1--$>$10 & 0.605 \\
CLI sheet/step & 1.15 & 1.05--1.24 & $<$0.1--$>$10 & 0.061 & & 2.90 & 2.76--3.04 & $<$0.1--$>$10 & 0.002 \\
CLI sheet/comp & 0.64 & 0.56--0.73 & $<$0.1--$>$10 & 0.005 & & 0.61 & 0.50--0.74 & 0.20--1.91 & 0.002 \\

\bottomrule
\end{tabular}
\end{table*}

\begin{table*}[t]
\caption{\textbf{Absolute cost anchors the ratios.} Median cost per run in US cents at list prices, with each configuration's ratio to \cfg{MCP-24}. (a) Chains by number of operations $k$, pooled over ledgers. (b) Repetition tasks on the small (S) and large (L) ledger; Fan S is the one-write control.}
\label{tab:results}
\newcommand{\chainrows}{MCP-24 & 0.05 & 0.15 & 0.24 & 0.44 & 1.00 &  & 1.15 & 2.89 & 5.21 & 7.03 & 1.00 \\
MCP-102 & 0.12 & 0.29 & 0.40 & 0.71 & 1.79 &  & 1.52 & 5.51 & 7.28 & 11.00 & 1.57 \\
CLI skill/step & 0.13 & 0.29 & 0.57 & 0.88 & 2.08 &  & 1.73 & 5.09 & 8.77 & 11.33 & 1.61 \\
CLI skill/comp & 0.15 & 0.33 & 0.41 & 0.74 & 2.08 &  & 1.82 & 2.34 & 7.49 & 6.46 & 1.22 \\
CLI help/comp & 0.13 & 0.25 & 0.42 & 0.79 & 1.99 &  & 2.03 & 5.57 & 8.07 & 9.30 & 1.62 \\
CLI installed/comp & 0.21 & 0.36 & 0.63 & 0.94 & 2.74 &  & 2.96 & 7.85 & 7.79 & 8.74 & 1.95 \\
CLI sheet/step & 0.06 & 0.26 & 0.34 & 0.58 & 1.28 &  & 1.07 & 4.87 & 7.42 & 9.46 & 1.24 \\
CLI sheet/comp & 0.06 & 0.15 & 0.23 & 0.59 & 1.21 &  & 1.07 & 3.62 & 3.49 & 4.99 & 0.89 \\
}
\newcommand{\looprows}{MCP-24 & 0.60 & 0.76 & 0.11 & 0.71 & 1.00 &  & 9.91 & 12.52 & 1.83 & 11.70 & 1.00 \\
MCP-102 & 1.51 & 0.90 & 0.20 & 0.94 & 1.53 &  & 10.46 & 16.05 & 3.10 & 16.95 & 1.34 \\
CLI skill/comp & 0.32 & 0.36 & 0.22 & 0.53 & 0.79 &  & 8.11 & 4.20 & 2.60 & 5.10 & 0.64 \\
CLI installed/comp & 0.41 & 0.72 & 0.38 & 0.73 & 1.18 &  & 5.77 & 9.38 & 5.49 & 8.40 & 1.11 \\
CLI sheet/step & 0.56 & 0.86 & 0.16 & 0.99 & 1.15 &  & 64.90 & 70.91 & 2.46 & 15.86 & 2.90 \\
CLI sheet/comp & 0.23 & 0.30 & 0.18 & 0.47 & 0.64 &  & 6.91 & 8.64 & 1.61 & 4.40 & 0.61 \\
}
\small
\setlength{\tabcolsep}{4pt}
\begin{tabular}{@{}lrrrrrcrrrrr@{}}
\toprule
\textbf{(a) Chains} & \multicolumn{5}{c}{\textbf{Haiku 5.5}} & & \multicolumn{5}{c}{\textbf{Sonnet 5.5}} \\
\cmidrule(lr){2-6}\cmidrule(lr){8-12}
\textbf{Configuration} & $k$=1 & 2 & 4 & 8 & ratio & & $k$=1 & 2 & 4 & 8 & ratio \\
\midrule
MCP-24 & 0.05 & 0.15 & 0.24 & 0.44 & 1.00 &  & 1.15 & 2.89 & 5.21 & 7.03 & 1.00 \\
MCP-102 & 0.12 & 0.29 & 0.40 & 0.71 & 1.79 &  & 1.52 & 5.51 & 7.28 & 11.00 & 1.57 \\
CLI skill/step & 0.13 & 0.29 & 0.57 & 0.88 & 2.08 &  & 1.73 & 5.09 & 8.77 & 11.33 & 1.61 \\
CLI skill/comp & 0.15 & 0.33 & 0.41 & 0.74 & 2.08 &  & 1.82 & 2.34 & 7.49 & 6.46 & 1.22 \\
CLI help/comp & 0.13 & 0.25 & 0.42 & 0.79 & 1.99 &  & 2.03 & 5.57 & 8.07 & 9.30 & 1.62 \\
CLI installed/comp & 0.21 & 0.36 & 0.63 & 0.94 & 2.74 &  & 2.96 & 7.85 & 7.79 & 8.74 & 1.95 \\
CLI sheet/step & 0.06 & 0.26 & 0.34 & 0.58 & 1.28 &  & 1.07 & 4.87 & 7.42 & 9.46 & 1.24 \\
CLI sheet/comp & 0.06 & 0.15 & 0.23 & 0.59 & 1.21 &  & 1.07 & 3.62 & 3.49 & 4.99 & 0.89 \\

\midrule
\textbf{(b) Repetition} & Bulk S & Bulk L & Fan S & Fan L & ratio & & Bulk S & Bulk L & Fan S & Fan L & ratio \\
\midrule
MCP-24 & 0.60 & 0.76 & 0.11 & 0.71 & 1.00 &  & 9.91 & 12.52 & 1.83 & 11.70 & 1.00 \\
MCP-102 & 1.51 & 0.90 & 0.20 & 0.94 & 1.53 &  & 10.46 & 16.05 & 3.10 & 16.95 & 1.34 \\
CLI skill/comp & 0.32 & 0.36 & 0.22 & 0.53 & 0.79 &  & 8.11 & 4.20 & 2.60 & 5.10 & 0.64 \\
CLI installed/comp & 0.41 & 0.72 & 0.38 & 0.73 & 1.18 &  & 5.77 & 9.38 & 5.49 & 8.40 & 1.11 \\
CLI sheet/step & 0.56 & 0.86 & 0.16 & 0.99 & 1.15 &  & 64.90 & 70.91 & 2.46 & 15.86 & 2.90 \\
CLI sheet/comp & 0.23 & 0.30 & 0.18 & 0.47 & 0.64 &  & 6.91 & 8.64 & 1.61 & 4.40 & 0.61 \\

\bottomrule
\end{tabular}
\end{table*}

\section{Full results of the follow-ups}
\label{app:followup}
Tables~\ref{tab:ablation}, \ref{tab:rewrite} and~\ref{tab:isolation} give every ratio behind Figure~\ref{fig:followup}, with its unadjusted 95\% Welch interval; bold marks a Welch $t$-test that is significant after Holm adjustment within each block.

\begin{table*}[t]
\caption{\textbf{Ablation wave (commit \texttt{0277747}): the composed CLI with each command sheet.} First row: the full sheet relative to \cfg{MCP-24}; variants: relative to the full sheet; last block: the main effect of removing each element in the two-by-two design (interaction unadjusted). Bold: Holm-adjusted $p<0.05$ within each block.}
\label{tab:ablation}
\newcommand{\ablrows}{Full sheet vs \cfg{MCP-24} & 1,134 & \textbf{1.19 (1.10--1.30)} & \textbf{0.57 (0.48--0.67)} & & 0.90 (0.75--1.08) & \textbf{0.59 (0.43--0.82)} \\
\midrule
Full sheet (reference) & 1,134 & 1 & 1 & & 1 & 1 \\
No output shapes & 608 & 1.04 (0.98--1.11) & 0.99 (0.87--1.12) & & 1.23 (1.02--1.48) & 1.11 (0.73--1.69) \\
No options & 915 & 1.18 (1.06--1.31) & 1.05 (0.88--1.26) & & 0.94 (0.79--1.13) & 0.99 (0.69--1.42) \\
Names only & 389 & \textbf{1.36 (1.26--1.48)} & 1.05 (0.89--1.24) & & 1.09 (0.89--1.32) & 1.21 (0.89--1.66) \\
Every command & 4,620 & 0.96 (0.86--1.08) & 1.00 (0.89--1.14) & & 0.95 (0.77--1.18) & 1.30 (0.90--1.89) \\
}
\newcommand{\factrows}{Removing the options & & \textbf{1.24 (1.17--1.32)} & 1.05 (0.94--1.18) & & 0.92 (0.81--1.03) & 1.04 (0.82--1.31) \\
Removing the output shapes & & \textbf{1.10 (1.03--1.17)} & 0.99 (0.89--1.11) & & \textbf{1.19 (1.05--1.34)} & 1.17 (0.92--1.48) \\
Interaction (both removed) & & 1.11 (0.99--1.26) & 1.00 (0.81--1.25) & & 0.94 (0.73--1.20) & 1.10 (0.69--1.76) \\
}
\small
\setlength{\tabcolsep}{4pt}
\begin{tabular}{@{}lrrrcrr@{}}
\toprule
 & & \multicolumn{2}{c}{\textbf{Haiku 5.5}} & & \multicolumn{2}{c}{\textbf{Sonnet 5.5}} \\
\cmidrule(lr){3-4}\cmidrule(lr){6-7}
\textbf{Sheet} & \textbf{Tokens} & Chains & Repetition & & Chains & Repetition \\
\midrule
Full sheet vs \cfg{MCP-24} & 1,134 & \textbf{1.19 (1.10--1.30)} & \textbf{0.57 (0.48--0.67)} & & 0.90 (0.75--1.08) & \textbf{0.59 (0.43--0.82)} \\
\midrule
Full sheet (reference) & 1,134 & 1 & 1 & & 1 & 1 \\
No output shapes & 608 & 1.04 (0.98--1.11) & 0.99 (0.87--1.12) & & 1.23 (1.02--1.48) & 1.11 (0.73--1.69) \\
No options & 915 & 1.18 (1.06--1.31) & 1.05 (0.88--1.26) & & 0.94 (0.79--1.13) & 0.99 (0.69--1.42) \\
Names only & 389 & \textbf{1.36 (1.26--1.48)} & 1.05 (0.89--1.24) & & 1.09 (0.89--1.32) & 1.21 (0.89--1.66) \\
Every command & 4,620 & 0.96 (0.86--1.08) & 1.00 (0.89--1.14) & & 0.95 (0.77--1.18) & 1.30 (0.90--1.89) \\

\midrule
\multicolumn{7}{@{}l}{\textit{Main effects, two-by-two design}} \\
Removing the options & & \textbf{1.24 (1.17--1.32)} & 1.05 (0.94--1.18) & & 0.92 (0.81--1.03) & 1.04 (0.82--1.31) \\
Removing the output shapes & & \textbf{1.10 (1.03--1.17)} & 0.99 (0.89--1.11) & & \textbf{1.19 (1.05--1.34)} & 1.17 (0.92--1.48) \\
Interaction (both removed) & & 1.11 (0.99--1.26) & 1.00 (0.81--1.25) & & 0.94 (0.73--1.20) & 1.10 (0.69--1.76) \\

\bottomrule
\end{tabular}
\end{table*}

\begin{table*}[t]
\caption{\textbf{Rewrite wave (commit \texttt{1322f84}): each configuration relative to its own version's MCP server}, main experiment (\cfg{MCP-24}) $\rightarrow$ rewritten product (\cfg{MCP-46}). Change: the ratio of the two ratios. Last row: the paper's commit re-run, as a control for drift. --: not run in the main experiment. Bold: Holm-adjusted $p<0.05$.}
\label{tab:rewrite}
\newcommand{\rewriterows}{CLI help/comp & 1.99 $\rightarrow$ \textbf{2.00 (1.91--2.09)} & -- $\rightarrow$ 1.01 (0.94--1.08) & & 1.62 $\rightarrow$ \textbf{1.34 (1.08--1.66)} & -- $\rightarrow$ \textbf{0.62 (0.58--0.66)} \\
\quad change & $\times$1.00 (0.92--1.09) & -- & & $\times$0.82 (0.68--0.99) & -- \\
CLI skill/comp & 2.08 $\rightarrow$ \textbf{1.50 (1.42--1.58)} & 0.79 $\rightarrow$ \textbf{0.72 (0.66--0.79)} & & 1.22 $\rightarrow$ 1.02 (0.83--1.24) & 0.64 $\rightarrow$ \textbf{0.42 (0.26--0.69)} \\
\quad change & $\times$\textbf{0.72 (0.67--0.78)} & $\times$0.92 (0.77--1.08) & & $\times$0.84 (0.69--1.01) & $\times$0.65 (0.41--1.04) \\
CLI sheet/step & 1.28 $\rightarrow$ \textbf{1.12 (1.05--1.20)} & 1.15 $\rightarrow$ \textbf{0.77 (0.69--0.87)} & & 1.24 $\rightarrow$ 1.01 (0.83--1.23) & 2.90 $\rightarrow$ \textbf{0.73 (0.71--0.77)} \\
\quad change & $\times$\textbf{0.88 (0.82--0.94)} & $\times$\textbf{0.68 (0.59--0.77)} & & $\times$0.81 (0.67--0.99) & $\times$\textbf{0.25 (0.24--0.27)} \\
CLI sheet/comp & 1.21 $\rightarrow$ \textbf{0.90 (0.84--0.96)} & 0.64 $\rightarrow$ \textbf{0.48 (0.44--0.53)} & & 0.89 $\rightarrow$ \textbf{0.60 (0.49--0.74)} & 0.61 $\rightarrow$ \textbf{0.32 (0.29--0.34)} \\
\quad change & $\times$\textbf{0.74 (0.67--0.82)} & $\times$\textbf{0.76 (0.65--0.89)} & & $\times$\textbf{0.67 (0.54--0.84)} & $\times$\textbf{0.52 (0.43--0.63)} \\
\midrule
CLI sheet/comp, \texttt{0277747} re-run (drift) & $\times$0.99 (0.89--1.11) & $\times$0.89 (0.72--1.09) & & $\times$1.01 (0.83--1.24) & $\times$0.97 (0.70--1.34) \\
}
\small
\setlength{\tabcolsep}{4pt}
\begin{tabular}{@{}lrrcrr@{}}
\toprule
 & \multicolumn{2}{c}{\textbf{Haiku 5.5}} & & \multicolumn{2}{c}{\textbf{Sonnet 5.5}} \\
\cmidrule(lr){2-3}\cmidrule(lr){5-6}
\textbf{Configuration} & Chains & Repetition & & Chains & Repetition \\
\midrule
CLI help/comp & 1.99 $\rightarrow$ \textbf{2.00 (1.91--2.09)} & -- $\rightarrow$ 1.01 (0.94--1.08) & & 1.62 $\rightarrow$ \textbf{1.34 (1.08--1.66)} & -- $\rightarrow$ \textbf{0.62 (0.58--0.66)} \\
\quad change & $\times$1.00 (0.92--1.09) & -- & & $\times$0.82 (0.68--0.99) & -- \\
CLI skill/comp & 2.08 $\rightarrow$ \textbf{1.50 (1.42--1.58)} & 0.79 $\rightarrow$ \textbf{0.72 (0.66--0.79)} & & 1.22 $\rightarrow$ 1.02 (0.83--1.24) & 0.64 $\rightarrow$ \textbf{0.42 (0.26--0.69)} \\
\quad change & $\times$\textbf{0.72 (0.67--0.78)} & $\times$0.92 (0.77--1.08) & & $\times$0.84 (0.69--1.01) & $\times$0.65 (0.41--1.04) \\
CLI sheet/step & 1.28 $\rightarrow$ \textbf{1.12 (1.05--1.20)} & 1.15 $\rightarrow$ \textbf{0.77 (0.69--0.87)} & & 1.24 $\rightarrow$ 1.01 (0.83--1.23) & 2.90 $\rightarrow$ \textbf{0.73 (0.71--0.77)} \\
\quad change & $\times$\textbf{0.88 (0.82--0.94)} & $\times$\textbf{0.68 (0.59--0.77)} & & $\times$0.81 (0.67--0.99) & $\times$\textbf{0.25 (0.24--0.27)} \\
CLI sheet/comp & 1.21 $\rightarrow$ \textbf{0.90 (0.84--0.96)} & 0.64 $\rightarrow$ \textbf{0.48 (0.44--0.53)} & & 0.89 $\rightarrow$ \textbf{0.60 (0.49--0.74)} & 0.61 $\rightarrow$ \textbf{0.32 (0.29--0.34)} \\
\quad change & $\times$\textbf{0.74 (0.67--0.82)} & $\times$\textbf{0.76 (0.65--0.89)} & & $\times$\textbf{0.67 (0.54--0.84)} & $\times$\textbf{0.52 (0.43--0.63)} \\
\midrule
CLI sheet/comp, \texttt{0277747} re-run (drift) & $\times$0.99 (0.89--1.11) & $\times$0.89 (0.72--1.09) & & $\times$1.01 (0.83--1.24) & $\times$0.97 (0.70--1.34) \\

\bottomrule
\end{tabular}
\end{table*}

\begin{table*}[t]
\caption{\textbf{Isolation wave (commit \texttt{1322f84}, nothing else running).} Each block names its baseline. Last row: the CLI's change since \texttt{0277747}, against a 24-tool server in both versions. Bold: Holm-adjusted $p<0.05$ within each block.}
\label{tab:isolation}
\newcommand{\isorows}{\multicolumn{6}{@{}l}{\textit{Relative to \cfg{MCP-46}}} \\
\cfg{MCP-46}, 24 tools only & \textbf{0.88 (0.81--0.96)} & 1.02 (0.98--1.07) & & 0.89 (0.73--1.08) & \textbf{0.95 (0.93--0.97)} \\
CLI sheet/comp & \textbf{0.84 (0.76--0.92)} & \textbf{0.53 (0.46--0.60)} & & \textbf{0.61 (0.49--0.76)} & \textbf{0.37 (0.21--0.65)} \\
CLI sheet/comp, ids only & \textbf{0.86 (0.78--0.94)} & \textbf{0.56 (0.50--0.62)} & & \textbf{0.66 (0.52--0.82)} & \textbf{0.52 (0.42--0.65)} \\
\midrule
\multicolumn{6}{@{}l}{\textit{Relative to \cfg{MCP-46} serving 24 tools}} \\
CLI sheet/comp & 0.95 (0.89--1.02) & \textbf{0.52 (0.45--0.59)} & & \textbf{0.69 (0.56--0.84)} & \textbf{0.39 (0.23--0.68)} \\
CLI sheet/comp, ids only & 0.97 (0.93--1.02) & \textbf{0.55 (0.49--0.61)} & & \textbf{0.74 (0.60--0.91)} & \textbf{0.55 (0.44--0.68)} \\
\midrule
\multicolumn{6}{@{}l}{\textit{Further comparisons}} \\
CLI sheet/comp, ids only $\div$ codes allowed & 1.02 (0.95--1.10) & 1.05 (0.90--1.24) & & 1.07 (0.85--1.35) & 1.39 (0.89--2.19) \\
CLI sheet/comp $\div$ 24-tool server: change since \texttt{0277747} & $\times$\textbf{0.79 (0.71--0.87)} & $\times$0.81 (0.67--0.97) & & $\times$0.77 (0.62--0.96) & $\times$0.64 (0.40--1.02) \\
}
\small
\setlength{\tabcolsep}{4pt}
\begin{tabular}{@{}lrrcrr@{}}
\toprule
 & \multicolumn{2}{c}{\textbf{Haiku 5.5}} & & \multicolumn{2}{c}{\textbf{Sonnet 5.5}} \\
\cmidrule(lr){2-3}\cmidrule(lr){5-6}
\textbf{Configuration} & Chains & Repetition & & Chains & Repetition \\
\midrule
\multicolumn{6}{@{}l}{\textit{Relative to \cfg{MCP-46}}} \\
\cfg{MCP-46}, 24 tools only & \textbf{0.88 (0.81--0.96)} & 1.02 (0.98--1.07) & & 0.89 (0.73--1.08) & \textbf{0.95 (0.93--0.97)} \\
CLI sheet/comp & \textbf{0.84 (0.76--0.92)} & \textbf{0.53 (0.46--0.60)} & & \textbf{0.61 (0.49--0.76)} & \textbf{0.37 (0.21--0.65)} \\
CLI sheet/comp, ids only & \textbf{0.86 (0.78--0.94)} & \textbf{0.56 (0.50--0.62)} & & \textbf{0.66 (0.52--0.82)} & \textbf{0.52 (0.42--0.65)} \\
\midrule
\multicolumn{6}{@{}l}{\textit{Relative to \cfg{MCP-46} serving 24 tools}} \\
CLI sheet/comp & 0.95 (0.89--1.02) & \textbf{0.52 (0.45--0.59)} & & \textbf{0.69 (0.56--0.84)} & \textbf{0.39 (0.23--0.68)} \\
CLI sheet/comp, ids only & 0.97 (0.93--1.02) & \textbf{0.55 (0.49--0.61)} & & \textbf{0.74 (0.60--0.91)} & \textbf{0.55 (0.44--0.68)} \\
\midrule
\multicolumn{6}{@{}l}{\textit{Further comparisons}} \\
CLI sheet/comp, ids only $\div$ codes allowed & 1.02 (0.95--1.10) & 1.05 (0.90--1.24) & & 1.07 (0.85--1.35) & 1.39 (0.89--2.19) \\
CLI sheet/comp $\div$ 24-tool server: change since \texttt{0277747} & $\times$\textbf{0.79 (0.71--0.87)} & $\times$0.81 (0.67--0.97) & & $\times$0.77 (0.62--0.96) & $\times$0.64 (0.40--1.02) \\

\bottomrule
\end{tabular}
\end{table*}

\end{document}